\documentclass[aps,prb,twocolumn,amsmath,amssymb,floatfix]{revtex4-2}

\usepackage{graphicx}
\usepackage{bm}
\usepackage{mathtools}
\usepackage{braket}
\usepackage[dvipsnames]{xcolor}
\usepackage[colorlinks=true,linkcolor=MidnightBlue,citecolor=MidnightBlue,urlcolor=MidnightBlue]{hyperref}

\newcommand{\Tr}{\operatorname{Tr}}
\newcommand{\U}{\mathrm{U}}
\newcommand{\Pop}{\mathcal{P}}
\newcommand{\sech}{\operatorname{sech}}
\newcommand{\SSH}{\mathrm{SSH}}

\newcommand{\bsig}{\bm{\sigma}}
\newcommand{\dd}{\mathrm{d}}
\newcommand{\chg}[1]{#1}

\makeatletter
\let\S@addtocontents\addtocontents
\renewcommand{\addtocontents}[2]{}
\let\S@affiliation\affiliation
\makeatother
\DeclareRobustCommand{\Mref}[1]{{\hypersetup{linkcolor=cyan}\ref{#1}}}
\DeclareRobustCommand{\Meqref}[1]{{\hypersetup{linkcolor=cyan}\eqref{#1}}}

\begin{document}

\title{Thermal topology of square-root and $2^n$-root topological insulators
	}

\author{A. M. Marques}
\email{anselmomagalhaes@ua.pt}
\affiliation{Department of Physics $\&$ i3N, University of Aveiro, 3810-193 Aveiro, Portugal}

\begin{abstract}
Square-root topological insulators inherit their topology from a parent Hamiltonian that appears as one block of the squared Hamiltonian, while their own band invariants are in general not quantized. We ask how this inheritance survives at finite temperature, using the Uhlmann phase as a topological measure for thermal states. For chiral square-root Hamiltonians, we show that the Gibbs state restricted to the parent sector is an exact function of the parent Hamiltonian alone. It is therefore a rescaled version of the parent itself, with the eigenstates of the parent and with thermal weights set by the square-root spectrum. For the square-root Su-Schrieffer-Heeger chain and for the diamond chain, the Uhlmann phase of the full Gibbs state varies continuously with temperature and couplings, whereas the Uhlmann phase of the parent sector is quantized and undergoes a thermally driven topological transition, with closed-form critical temperatures in the flat-band limit. The residual sector carries a nonquantized phase or is trivial. The construction extends to $2^n$-root models through a recursion of thermal weights. For the fourth-root Su-Schrieffer-Heeger chain and the fourth-root Creutz ladder, the parent-sector phase remains quantized, with critical temperatures several times lower than at the square-root level. In two dimensions, for the square-root and fourth-root Haldane models, both the parent and the residual sectors carry quantized Uhlmann numbers, which at low temperature equal the Chern number of the upper parent band. \chg{For noninteracting fermions at finite chemical potential, the reduced state of the parent modes is again a rescaled parent with a quantized Uhlmann phase, whose critical temperature is lowered by Pauli blocking and vanishes at a critical chemical potential.} Finally, we derive an exact analytical relation between the Gibbs states of the square-root and squared models in the form of a matrix raised to a matrix power. This relation can be inverted when the chemical potentials lie in the finite-energy gaps that host the square-root edge states.
\end{abstract}

\maketitle

\section{Introduction}
\label{sec:intro}

Topological phases of noninteracting fermions are characterized by quantized invariants of their Bloch bands, such as the Zak phase in one dimension and the Chern number in two~\cite{Berry1984,Zak1989,TKNN1982,Hasan2010,Qi2011,Chiu2016,Asboth2016}. These invariants are defined for pure states, i.e., for the ground state of the system. At finite temperature, or when the system is coupled to an environment, the state is mixed, and the extension of topological invariants to density matrices has been pursued along several directions~\cite{Diehl2011,Rivas2013,Viyuela2014,Viyuela2014b,Huang2014,Budich2015,Linzner2016,Grusdt2017,Bardyn2018,deGroot2022,Ma2023,Hannukainen2026}. Among them, the Uhlmann phase~\cite{Uhlmann1986,Uhlmann1991}, the holonomy acquired by the amplitudes of a density matrix under parallel transport, provides a direct generalization of the Berry phase to mixed states. Viyuela, Rivas, and Martin-Delgado showed that, for one-dimensional \chg{(1D)} two-band models with chiral symmetry, the Uhlmann phase of the thermal state is quantized and drops from $\pi$ to $0$ at a critical temperature~\cite{Viyuela2014}. In two dimensions \chg{(2D)}, the winding of the Uhlmann phase defines an integer Uhlmann number~\cite{Viyuela2014b}. Such topological Uhlmann phases have been observed with superconducting qubits~\cite{Viyuela2018} and on quantum computers~\cite{Mastandrea2025}, and have been studied for a variety of systems~\cite{Hubner1993,Viyuela2015,He2018,Leonforte2019,Hou2021,MorachisGalindo2021,Wang2025,Wang2025b,Hou2026,Vasani2026}. Other mixed-state geometric phases, such as the interferometric phase~\cite{Sjoqvist2000} and the ensemble geometric phase~\cite{Linzner2016,Bardyn2018}, behave differently at finite temperature.

Square-root topological insulators~\cite{Arkinstall2017} are lattice models whose squared Hamiltonian is block diagonal, with one block (the parent) being a known topological insulator up to a constant energy shift, and the other block corresponding to a residual lattice. Their edge states appear in finite-energy gaps and inherit their topological protection from the parent~\cite{Arkinstall2017,Kremer2020,Ezawa2020}. Square-root topology has been realized in photonic~\cite{Kremer2020,Yan2021,Kang2023,Yan2023,Wu2021,Lin2021}, acoustic~\cite{Yan2020,Geng2021,Wu2023,Geng2023}, and electric-circuit~\cite{Song2020,Song2022,Guo2023} platforms, and it has been generalized to higher-order~\cite{Mizoguchi2020,Song2020,Matsumoto2023}, semimetallic~\cite{Mizoguchi2021c,Song2022}, symmetry-protected~\cite{Yoshida2021}, Floquet~\cite{Bomantara2022,Zhou2022}, and non-Hermitian~\cite{Lin2021,Zhou2022,Deng2022,Viedma2024} settings. Repeating the construction yields $2^n$-root topological insulators~\cite{Marques2021b,Marques2021c,Dias2021,Marques2023,Viedma2024,Cui2023,Wei2023,Geng2024}, whose $2^n$-th power contains the parent. 
A characteristic feature of many of these models is that the band invariants of the square-root (child) model itself, such as its Zak phases, are generally not quantized~\cite{Kremer2020,Marques2021b}, even though its edge states are topologically protected.

In this work we ask whether the topology inherited from the parent survives at finite temperature and how it can be read off from the thermal state of the child model, which is the physical system. We find that the Uhlmann phase of the full Gibbs state of a \chg{1D} square-root model is not quantized, mirroring its nonquantized Zak phases. However, the Gibbs state restricted to the parent sector, i.e., to the sites that form the parent lattice upon squaring, is 
a function of the parent Hamiltonian alone. This parent-sector state shares the eigenvectors of the parent, so it is a rescaled version of the parent itself, while its temperature dependence is controlled by the square-root spectrum. As a consequence, its Uhlmann phase is quantized to $0$ or $\pi$ for \chg{1D} chiral parents, and it displays a thermal transition with a critical temperature that differs from that of the parent's own Gibbs state. We illustrate these results for the square-root Su-Schrieffer-Heeger (SSH)~\cite{Su1979} chain, also known as the $t_1t_1t_2t_2$ chain~\cite{Arkinstall2017,Marques2021b,Dias2025}, and for the diamond chain~\cite{Kremer2020,Pelegri2019,Mukherjee2018}, whose parent is a Creutz ladder~\cite{Creutz1999}. The residual sector has a nonquantized Uhlmann phase in the former and is trivial in the latter. We extend the parent-sector construction to $2^n$-root models and verify it for the fourth-root SSH chain~\cite{Marques2021b} and for the fourth-root Creutz ladder, i.e., the square root of the diamond chain~\cite{Marques2023}. In \chg{2D}, we consider square-root and fourth-root versions of the Haldane model~\cite{Haldane1988,Ezawa2020,Marques2021c} and find that the Uhlmann numbers of both the parent and the residual sectors are quantized and nontrivial, consistent with the topology of the residual bands found at zero temperature~\cite{Marques2023}. \chg{For noninteracting fermions~\cite{Mera2017} at finite chemical potential, restricting the many-body state to the parent sites is a genuine partial trace, and the reduced state is again a rescaled parent with a quantized Uhlmann phase. Pauli blocking lowers its critical temperature, which vanishes at a critical chemical potential.} Finally, we derive an exact analytical relation between the Gibbs states of the child and squared models in the form of a matrix raised to a matrix power~\cite{Barradas1994,Cardoso2018}, which can be inverted when the chemical potentials lie in the finite-energy gaps that host the square-root edge states.

The paper is organized as follows. Section~\ref{sec:uhlmann} reviews the Uhlmann phase of thermal states. Section~\ref{sec:sqrt} derives the block structure of the Gibbs state of a square-root Hamiltonian, the parent- and residual-sector states, their $2^n$-root generalization, and the exact relation between child and parent Gibbs states. Sections~\ref{sec:ssh} and \ref{sec:diamond} present results for the square-root SSH and diamond chains, Sec.~\ref{sec:fourth} for the fourth-root SSH chain and Creutz ladder, and Sec.~\ref{sec:haldane} for the square-root and fourth-root Haldane models. \chg{Section~\ref{sec:fermions} extends the construction to noninteracting fermions at finite chemical potential.} Section~\ref{sec:conclusions} concludes. Derivations, numerical methods, model details, and additional data are given in the Supplemental Material~\cite{SM}.

\section{Uhlmann phase of thermal states}
\label{sec:uhlmann}

We consider a Bloch Hamiltonian $H(k)$ in contact with a thermal reservoir at temperature $T=1/\beta$ ($k_B=1$) and, following Refs.~\cite{Viyuela2014,Viyuela2014b}, the thermal state at each momentum
\begin{equation}
\rho_k=\frac{e^{-\beta H(k)}}{Z_k},\qquad Z_k=\Tr e^{-\beta H(k)}.
\label{eq:gibbs}
\end{equation}
A uniform energy shift, $H\to H-\mu$, cancels between numerator and denominator, so $\rho_k$ does not depend on where the chemical potential is placed. This will be relevant in Sec.~\ref{sec:matrixpower}.

An amplitude of $\rho_k$ is any matrix $w_k$ with $\rho_k=w_kw_k^\dagger$, e.g., $w_k=\sqrt{\rho_k}\,V_k$ with $V_k$ unitary. Uhlmann's parallel-transport condition, $w_k^\dagger\partial_kw_k=(\partial_kw_k^\dagger)w_k$, fixes $V_k$ along a path~\cite{Uhlmann1986,Uhlmann1991}. Writing $\rho_k=\sum_ip_i\ket{u_i}\bra{u_i}$ in its eigenbasis, the transport is generated by the Uhlmann connection~\cite{Hubner1993,Viyuela2014}
\begin{equation}
A_\U=\sum_{i\neq j}\frac{(\sqrt{p_i}-\sqrt{p_j})^2}{p_i+p_j}\ket{u_i}\braket{u_i|\partial_ku_j}\bra{u_j}.
\label{eq:AU}
\end{equation}
For the Gibbs state~\eqref{eq:gibbs}, the coefficient reduces to $1-\sech[\beta(E_i-E_j)/2]$, which vanishes as $T\to\infty$ and tends to $1$ as $T\to0$. The Uhlmann phase acquired around the Brillouin zone (BZ), starting at $k_0$, is
\begin{equation}
\Phi_\U=\arg\Tr\Big[\rho_{k_0}\,\Pop e^{\oint A_\U\,\dd k}\Big],
\label{eq:PhiU}
\end{equation}
where $\Pop$ denotes path ordering. The argument of the trace, $\Tr[\rho_{k_0}\Pop e^{\oint A_\U dk}]$, is the Uhlmann amplitude, and $\Phi_\U$ is undefined where it vanishes. Path ordering is essential whenever the connection at different momenta does not commute, which is the generic situation for more than two bands. In that case $\Phi_\U$ also depends on the base point $k_0$; we use $k_0=0$ unless stated otherwise. Like the Zak phase, $\Phi_\U$ also depends on the choice of unit cell, which changes $H(k)$ by a $k$-dependent unitary transformation; we specify our conventions for each model~\cite{SM}. We evaluate Eq.~\eqref{eq:PhiU} numerically through a discretized parallel transport, in which each step is the unitary factor of the polar decomposition of $\sqrt{\rho_{k_j}}\sqrt{\rho_{k_{j+1}}}$. This scheme is gauge invariant and converges to the path-ordered exponential~\cite{SM}.

\textit{Two-band states.} For a two-level state $\rho_k=\frac12(1+r\,\hat{\mathbf n}\cdot\bsig)$, where $\bsig$ is the vector of Pauli matrices, with polarization $0\le r<1$ and unit vector $\hat{\mathbf n}(k)$, Eq.~\eqref{eq:AU} gives~\cite{Hubner1993,Viyuela2014}
\begin{equation}
A_\U=-\frac{i}{2}\Big(1-\sqrt{1-r^2}\Big)\big(\hat{\mathbf n}\times\partial_k\hat{\mathbf n}\big)\cdot\bsig.
\label{eq:AU2}
\end{equation}
If $\hat{\mathbf n}$ lies in a plane, which we take as the $xy$ plane with $\hat{\mathbf n}=(\cos\theta_k,\sin\theta_k,0)$, then $\hat{\mathbf n}\times\partial_k\hat{\mathbf n}=\theta_k'\,\hat{\mathbf z}$, with $\theta_k'=\frac{d\theta_k}{dk}$, and the connection is proportional to $\sigma_z$ at every $k$. Path ordering becomes trivial, and the trace in Eq.~\eqref{eq:PhiU} evaluates to $\cos\alpha$, with $\alpha=\gamma-\frac12\oint\sqrt{1-r^2}\,\theta_k'\,\dd k$. Here $\gamma=\frac12\oint\theta_k'\,\dd k=\pi W$ is the Zak phase of either band and $W$ the winding number of $\hat{\mathbf n}$. Since $\sin\gamma=0$,
\begin{equation}
\Phi_\U=\arg\Big[\cos\gamma\,\cos\Big(\frac12\oint\sqrt{1-r^2(k,T)}\,\theta_k'\,\dd k\Big)\Big],
\label{eq:PhiU2}
\end{equation}
which takes only the values $0$ and $\pi$, independently of $k_0$. For the Gibbs state of a planar two-band Hamiltonian $H=E_k\hat{\mathbf n}\cdot\bsig$, $r=\tanh(\beta E_k)$ and $\sqrt{1-r^2}=\sech(\beta E_k)$, and Eq.~\eqref{eq:PhiU2} reduces to the result of Ref.~\cite{Viyuela2014}. As $T\to0$, $r\to1$ and $\Phi_\U\to\gamma$, whereas $\Phi_\U\to0$ as $T\to\infty$. In the topological phase ($W=\pm1$), the integral in Eq.~\eqref{eq:PhiU2} grows monotonically with $T$, and the phase jumps from $\pi$ to $0$ at the critical temperature $T_c$ defined by
\begin{equation}
\frac12\left|\oint\sqrt{1-r^2(k,T_c)}\,\theta_k'\,\dd k\right|=\frac{\pi}{2},
\label{eq:Tc}
\end{equation}
where the Uhlmann amplitude vanishes. We stress that Eqs.~\eqref{eq:PhiU2} and \eqref{eq:Tc} hold for any planar two-band state, whatever the functional form of $r(k,T)$. This observation underlies the quantization found below.

\textit{Two dimensions.} For a \chg{2D} system, the Uhlmann phase $\Phi_\U(k_x)$ is computed along the closed loops $k_y\in[0,2\pi)$ at fixed $k_x$, and the Uhlmann number is its winding~\cite{Viyuela2014b},
\begin{equation}
n_\U=\frac{1}{2\pi}\oint\dd k_x\,\partial_{k_x}\Phi_\U(k_x).
\label{eq:nU}
\end{equation}
It is an integer whenever the Uhlmann amplitude does not vanish for any $k_x$, and it reduces to the Chern number of the dominant band as $T\to0$.

\section{Thermal states of square-root Hamiltonians}
\label{sec:sqrt}

\begin{figure}[t]
\centering
\includegraphics[width=\columnwidth]{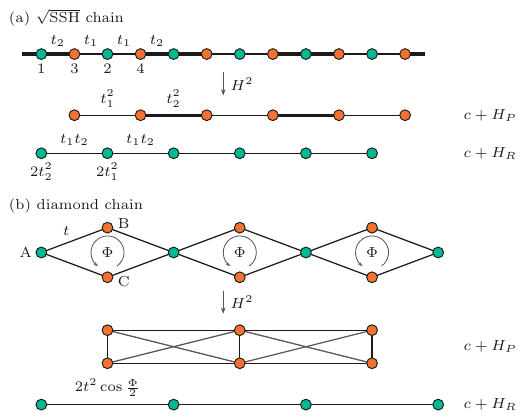}
\caption{Square-root chains and their squares. (a) Square-root SSH ($t_1t_1t_2t_2$) chain with four sites per unit cell. The numbers label the sites of one unit cell. Squaring yields the parent SSH chain on sites $3,4$ (orange), with hoppings $t_1^2$ and $t_2^2$, and a residual chain on sites $1,2$ (green), with uniform hopping $t_1t_2$ and staggered on-site energies $2t_2^2$ and $2t_1^2$. (b) Diamond chain threaded by a flux $\Phi$ per plaquette\chg{, with the Peierls phase counted positive anticlockwise (arrows)}. Squaring yields a Creutz ladder on the B and C sites (parent) and a single-band chain on the A sites (residual). Both squares contain the constant $c$, which is $c=t_1^2+t_2^2$ in (a) and $c=2t^2$ in (b).}
\label{fig:lattices}
\end{figure}

\subsection{Block structure of the Gibbs state}
\label{sec:block}

A chiral square-root Hamiltonian \cite{Ezawa2020,Marques2021b} acts on the direct sum $\mathcal H_P\oplus\mathcal H_R$ of a parent and a residual sector (dimensions $d_P$ and $d_R$) as
\begin{equation}
H=\begin{pmatrix}0&Q^\dagger\\ Q&0\end{pmatrix},\qquad
H^2=\begin{pmatrix}c+H_P&0\\0&c+H_R\end{pmatrix},
\label{eq:Hsqrt}
\end{equation}
with $Q^\dagger Q=c+H_P$ and $QQ^\dagger=c+H_R$ (see Fig.~\ref{fig:lattices}). The constant $c$ is the common on-site energy generated by squaring, and the parent Hamiltonian $H_P$ is a topological insulator. Since $Q^\dagger Q$ and $QQ^\dagger$ share their nonzero spectrum, every parent eigenpair, $H_P\ket{p_n}=E_n\ket{p_n}$ with $c+E_n>0$, has a residual partner $\ket{r_n}=Q\ket{p_n}/\sqrt{c+E_n}$ with $H_R\ket{r_n}=E_n\ket{r_n}$. The child eigenstates are $\ket{\psi_n^\pm}=(\ket{p_n}\pm\ket{r_n})/\sqrt2$ with energies $\pm\varepsilon_n$, $\varepsilon_n=\sqrt{c+E_n}$, complemented by zero modes in the kernels of $Q$ and $Q^\dagger$, whose numbers differ by $d_R-d_P$.

The exponential of $H$ separates into even and odd powers, $e^{-\beta H}=\cosh(\beta H)-\sinh(\beta H)$. The even part is a function of $H^2$ and is therefore block diagonal, whereas the odd part is block off-diagonal:
\begin{equation}
e^{-\beta H}=\begin{pmatrix}\cosh\big(\beta\sqrt{c+H_P}\big)&-S\,Q^\dagger\\-Q\,S&\cosh\big(\beta\sqrt{c+H_R}\big)\end{pmatrix},
\label{eq:expH}
\end{equation}
with $S=\sinh(\beta\sqrt{Q^\dagger Q})/\sqrt{Q^\dagger Q}$, an entire function of $Q^\dagger Q$. We define the parent-sector and residual-sector states as the normalized diagonal blocks of the child Gibbs state, $\rho_P=\Pi_P\rho\,\Pi_P/\Tr(\Pi_P\rho)$ and $\rho_R=\Pi_R\rho\,\Pi_R/\Tr(\Pi_R\rho)$, where $\Pi_{P,R}$ project onto the two sectors. Equation~\eqref{eq:expH} gives
\begin{equation}
\rho_P=\frac{\cosh\big(\beta\sqrt{c+H_P}\big)}{Z_P},\qquad
\rho_R=\frac{\cosh\big(\beta\sqrt{c+H_R}\big)}{Z_R},
\label{eq:rhoPR}
\end{equation}
with $Z_{P,R}=\Tr\cosh(\beta\sqrt{c+H_{P,R}})$. Several remarks are in order.

(i) $\rho_P$ is a function of $H_P$ only. In the parent eigenbasis, $\rho_P=\sum_np_n\ket{p_n}\bra{p_n}$ with $p_n=\cosh(\beta\varepsilon_n)/Z_P$. The parent-sector state is thus a rescaled version of the parent: it has exactly the eigenvectors of $H_P$, while its weights are controlled by the square-root energies $\varepsilon_n$. Likewise, $\rho_R$ is diagonal in the eigenbasis of $H_R$ with the same weights.

(ii) The weights increase with $E_n$. The population is therefore \textit{inverted} with respect to the parent's own Gibbs state, $\rho_P^{G}=e^{-\beta H_P}/Z_P^{G}$, and $\rho_P\to\ket{p_{\max}}\bra{p_{\max}}$ as $T\to0$. The reason is that the lowest child band, at energy $-\varepsilon_{\max}$, descends from the highest parent band.

(iii) The map $\rho\mapsto\rho_P$ is not a partial trace, since $\mathcal H_P\oplus\mathcal H_R$ is a direct sum and has no tensor-product structure. It is the state conditioned on finding the particle in the parent sublattice, i.e., the \textit{postselected} outcome of the projective measurement $\{\Pi_P,\Pi_R\}$, which succeeds with probability $w_P=Z_P/(Z_P+Z_R)$. Because the nonzero spectra coincide, $Z_R-Z_P$ equals the difference between the numbers of zero modes of $QQ^\dagger$ and $Q^\dagger Q$, which is $d_R-d_P$. Hence $w_P=1/2$ whenever $d_P=d_R$.

(iv) Since $H_P=-T\ln(Z_P^G\rho_P^G)$, the parent-sector state and the parent's Gibbs state determine each other exactly through Eq.~\eqref{eq:rhoPR},
\begin{equation}
\begin{aligned}
\rho_P&=\frac{\cosh\!\big(\beta\sqrt{c-T\ln(Z_P^G\rho_P^G)}\big)}{Z_P},\\
\rho_P^G&=\frac{e^{-\beta\chg{\{T^2[\cosh^{-1}(Z_P\rho_P)]^2-c\}}}}{Z_P^G}.
\end{aligned}
\label{eq:rhoPrhoG}
\end{equation}

\subsection{Two-band parents and quantization}
\label{sec:twoband}

For a two-band parent, $H_P=f_k+\mathbf d_k\cdot\bsig$, Eq.~\eqref{eq:rhoPR} takes the form $\rho_P=\frac12(1+r_P\,\hat{\mathbf d}\cdot\bsig)$ with
\begin{equation}
r_P=\frac{g_+-g_-}{g_++g_-},\qquad g_\pm=\cosh\Big(\beta\sqrt{c+f_k\pm|\mathbf d_k|}\Big).
\label{eq:rP}
\end{equation}
For a chiral parent ($f_k=0$), the identities $\cosh a\pm\cosh b$ give
\begin{equation}
\begin{aligned}
r_P&=\tanh(\beta\chg{\kappa_+})\tanh(\beta\chg{\kappa_-}),\\
\chg{\kappa_\pm}&=\tfrac12\Big(\sqrt{c+|\mathbf d_k|}\pm\sqrt{c-|\mathbf d_k|}\Big).
\end{aligned}
\label{eq:rPchiral}
\end{equation}
Since $\chg{\kappa_+}\chg{\kappa_-}=|\mathbf d_k|/2$ and $\tanh(\beta\chg{\kappa_+})\to1$ at low $T$, the parent-sector state approaches the Gibbs state of the parent, $r=\tanh(\beta|\mathbf d_k|)$, at a $k$-dependent effective temperature $T_{\mathrm{eff}}=2\chg{\kappa_+}T$ (up to the sign of the polarization, which does not affect the Uhlmann phase).

The key consequence is the following. If the parent's Bloch vector $\hat{\mathbf d}_k$ is planar, as for chiral (sublattice-symmetric) parents such as the SSH model, then $\rho_P$ is a planar two-band state, and Eq.~\eqref{eq:PhiU2} applies with $r\to r_P$:
\begin{equation}
\Phi_\U^{P}=\arg\Big[\cos\gamma_P\,\cos\Big(\frac12\oint\sqrt{1-r_P^2}\,\theta_k'\,\dd k\Big)\Big]\in\{0,\pi\}.
\label{eq:PhiUP}
\end{equation}
The parent-sector Uhlmann phase is quantized, equals the parent's Zak phase $\gamma_P$ at $T\to0$, and vanishes above the critical temperature $T_c^P$ defined by Eq.~\eqref{eq:Tc} with $r=r_P$. It is extracted from the Gibbs state of the child, and its temperature dependence is set by the square-root energies $\sqrt{c\pm|\mathbf d_k|}$, not by the parent energies $\pm|\mathbf d_k|$.

\textit{Flat-band limit.} In the limit where the child has flat bands at energies $0$ and $\pm\Omega$, i.e., $c+f_k-|\mathbf d_k|=0$ and $c+f_k+|\mathbf d_k|=\Omega^2$ for all $k$, one has $g_-=1$ and $r_P=\tanh^2(\beta\Omega/2)$. The integral in Eq.~\eqref{eq:Tc} then factorizes, and the condition $\sqrt{1-r_P^2}=1/2$ yields
\begin{equation}
T_c^P=\chg{\frac{\Omega}{2\tanh^{-1}\bigl[(3/4)^{1/4}\bigr]}}\approx0.3007\,\Omega.
\label{eq:TcFlat}
\end{equation}
For comparison, the Gibbs state of a flat-band chiral parent with $|\mathbf d_k|=\Delta$ has $T_c^{G}=\chg{\Delta/\tanh^{-1}(\sqrt3/2)}=\Delta/\ln(2+\sqrt3)\approx0.7593\,\Delta$~\cite{Viyuela2014}.

\subsection{Zero-temperature limits}
\label{sec:T0}

As $T\to0$, $\rho_P$ and $\rho_R$ become pure states of the highest parent and residual bands, so their Uhlmann phases tend to the corresponding Berry phases, $\gamma_P^{\max}$ and $\gamma_R^{\max}$. The child Gibbs state tends to the lowest child band, $\ket{\psi^-_{\max}}=(\ket{p_{\max}}-\ket{r_{\max}})/\sqrt2$. In the gauge $\ket{r_n}=Q\ket{p_n}/\sqrt{c+E_n}$, its Berry connection is the average of the parent and residual ones, hence
\begin{equation}
\Phi_\U(T\to0)=\tfrac12\big(\gamma_P^{\max}+\gamma_R^{\max}\big)\quad(\mathrm{mod}\ \pi).
\label{eq:T0}
\end{equation}
In \chg{1D}, $\gamma_P^{\max}\in\{0,\pi\}$ for a chiral parent, whereas $\gamma_R^{\max}$ is in general not quantized because the residual Hamiltonian \chg{has neither chiral symmetry nor an inversion axis at the center of the unit cell~\cite{Marques2019}}. Equation~\eqref{eq:T0} then explains why the Zak phases of square-root chains, and the Uhlmann phase of their Gibbs states, are not quantized. In \chg{2D}, the maps $\ket{p_n}\mapsto\ket{r_n}\mapsto\ket{\psi_n^\pm}$ are smooth isomorphisms between the corresponding Bloch bundles, so the lowest child band, the highest residual band, and the highest parent band all have the same Chern number. For a two-band parent this is $\chg{\mathcal C_P^{\max}}=-\chg{\mathcal C_P^{\min}}$, i.e., opposite to the Chern number $\chg{\mathcal C_P^{\min}}$ probed by the parent's own Gibbs state at $T\to0$.

\subsection{\texorpdfstring{$2^n$}{2n}-root models}
\label{sec:2n}

A $2^n$-root model is obtained by iterating the construction~\cite{Marques2021b,Marques2021c,Marques2023}: $H_m^2=(c_m+H_{m-1})\oplus(c_m+H_{R_m})$ for $m=1,\dots,n$, with $H_0\equiv H_P$. Applying Eq.~\eqref{eq:expH} at the outermost level gives $\cosh(\beta\sqrt{c_n+H_{n-1}})$ in the sector of $H_{n-1}$. Each further projection replaces a function $F(H_m)$ by its even part evaluated at the energies $\pm\sqrt{c_m+\lambda}$ of $H_m$, because the eigenstates $(\ket{p}\pm\ket{r})/\sqrt2$ of $H_m$ have weight $1/2$ in the inner sector. Iterating down to the original parent sector yields~\cite{SM}
\begin{equation}
\begin{aligned}
\rho_P^{(n)}&\propto\sum_mW_m^{(n)}\ket{p_m}\bra{p_m},\\
W_m^{(n)}&=\frac{1}{2^{n-1}}\sum_{\bm\sigma}\cosh\big(\beta\varepsilon^{(n)}_{m,\bm\sigma}\big),
\end{aligned}
\label{eq:rhoPn}
\end{equation}
where $\varepsilon^{(n)}_{m,\bm\sigma}=\sqrt{c_n+\sigma_{n-1}\sqrt{c_{n-1}+\cdots+\sigma_1\sqrt{c_1+E_m}}}$, with $\sigma_j=\pm1$, are the $2^{n-1}$ positive energies of the $2^n$-root model that descend from parent band $m$. For the fourth-root case,
\begin{equation}
\begin{aligned}
W_m^{(2)}=\tfrac12\Big[&\cosh\big(\beta\sqrt{c_2+\sqrt{c_1+E_m}}\big)\\
&+\cosh\big(\beta\sqrt{c_2-\sqrt{c_1+E_m}}\big)\Big].
\end{aligned}
\label{eq:W4}
\end{equation}
The parent sector of a $2^n$-root model is thus again a rescaled parent with the parent's eigenvectors. For planar two-band parents, its Uhlmann phase is quantized by Eq.~\eqref{eq:PhiU2} with $r=(W_+^{(n)}-W_-^{(n)})/(W_+^{(n)}+W_-^{(n)})$. The intermediate residual sectors are treated in the same way~\cite{SM}. In the fourth-root case, the weights in the sector $R_2$ are given by Eq.~\eqref{eq:W4} in the eigenbasis of $H_{R_2}$, with $\cosh(\beta\sqrt{c_2})$ for its zero modes, and the outermost sector $R_4$ carries $\cosh(\beta\sqrt{c_2+H_{R_4}})$. Section~\ref{sec:fourth} applies these results to \chg{1D} fourth-root chains.

\subsection{Exact relation between child and parent Gibbs states}
\label{sec:matrixpower}

Squaring a Hamiltonian does not square its thermal state, since $\rho^2\propto e^{-2\beta H}$. The Gibbs state of $H^2$ is instead obtained by raising $Z\rho=e^{-\beta H}$ to the matrix power $H$~\cite{Barradas1994,Cardoso2018},
\begin{equation}
\rho_{\mathrm{sq}}\equiv\frac{e^{-\beta H^2}}{Z_{\mathrm{sq}}}=\frac{(Z\rho)^{H}}{Z_{\mathrm{sq}}},\qquad A^B\equiv e^{B\ln A},
\label{eq:matpow}
\end{equation}
which is unambiguous because $Z\rho$ and $H$ commute. For commuting Hermitian matrices with $A>0$ and $B$ invertible, the relation $C=A^B$ can be inverted as $A=C^{B^{-1}}$~\cite{SM}. The inversion requires an invertible exponent, i.e., a Hamiltonian without zero-energy states. Square-root Hamiltonians typically violate this condition. For example, the square-root SSH chain has two zero-energy states at $k=0$, and the diamond chain has a zero-energy flat band. Moreover, $H^2$ contains the shift $c$. Both issues are resolved by placing chemical potentials $\mu_\pm=\pm\sqrt c$ at the energies of the square-root edge states, which lie in the finite-energy gaps. With $H_\pm=H-\mu_\pm$, we have $H_+H_-=H^2-c=H_P\oplus H_R$ and
\begin{equation}
\rho_{\mathrm{sq}}\equiv\frac{e^{-\beta(H_P\oplus H_R)}}{Z_{\mathrm{sq}}}=\frac{(Z_-\rho_-)^{H_+}}{Z_{\mathrm{sq}}}=\frac{(Z_+\rho_+)^{H_-}}{Z_{\mathrm{sq}}},
\label{eq:rhosq}
\end{equation}
where $\rho_\pm=e^{-\beta H_\pm}/Z_\pm$ and $Z_\pm=e^{\pm\beta\sqrt c}Z$. The inverse relations read
\begin{equation}
\rho_\mp=\frac{(Z_{\mathrm{sq}}\rho_{\mathrm{sq}})^{H_\pm^{-1}}}{Z_\mp}.
\label{eq:rhoinv}
\end{equation}
They hold whenever $H_\pm$ is invertible, i.e., whenever $\pm\sqrt c$ is not an eigenvalue of $H$. This is equivalent to the parent being gapped at zero energy, which is precisely the condition for its topological invariant to be defined. The parent's Gibbs state is the parent block, $\rho_P^G=\Pi_P(Z_-\rho_-)^{H_+}\Pi_P/Z_P^G$, and $Z_{\mathrm{sq}}=Z_P^G+Z_R^G$, which equals $2Z_P^G$ for isospectral blocks. In particular, $Z_{\mathrm{sq}}=2Z_{\SSH}$ for the square-root SSH chain. As noted above, $\rho_+=\rho_-=\rho$: the chemical potentials matter only through the exponents $H_\pm$. The requirement $(H-\mu)(H-\nu)=H^2-c$ fixes $\{\mu,\nu\}=\{\sqrt c,-\sqrt c\}$ uniquely. For a fourth-root model, the analogous relation uses the four chemical potentials $\pm\sqrt{c_2\pm\sqrt{c_1}}$, since $\prod_{j=1}^4(H-\mu_j)=(H^2-c_2)^2-c_1$~\cite{SM}. We verified Eqs.~\eqref{eq:rhosq} and \eqref{eq:rhoinv} numerically for the square-root SSH chain. 

\section{Square-root SSH chain}
\label{sec:ssh}

\begin{figure*}[t]
\centering
\includegraphics[width=\textwidth]{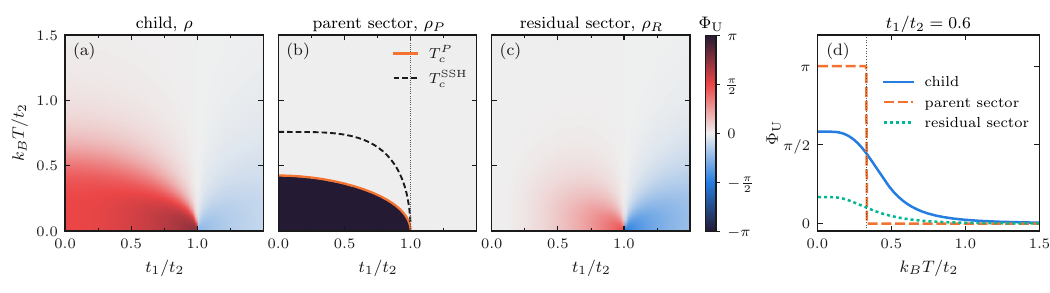}
\caption{Uhlmann phases of the square-root SSH chain as a function of $t_1/t_2$ and temperature. (a) Full child Gibbs state $\rho$. (b) Parent-sector state $\rho_P$ of Eq.~\eqref{eq:rhoPR}. The solid line is the critical temperature $T_c^P$ obtained from Eqs.~\eqref{eq:Tc} and \eqref{eq:rPchiral}, and the dashed line is the critical temperature $T_c^{\SSH}$ of the parent's own Gibbs state. (c) Residual-sector state $\rho_R$. (d) Uhlmann phases at $t_1/t_2=0.6$; the dotted vertical line marks $T_c^P$. Panels (a)--(c) share the cyclic color scale, in which $\Phi_\U=\pm\pi$ have the same color. Panel (b) takes only the values $0$ and $\pi$. We use $N_k=400$ momenta in (a)--(c) and $N_k=600$ in (d), with base point $k_0=0$.}
\label{fig:ssh}
\end{figure*}

The square-root SSH chain of Fig.~\ref{fig:lattices}(a) has the Bloch Hamiltonian
\begin{equation}
H(k)=-\begin{pmatrix}0&A_k\\A_k^\dagger&0\end{pmatrix},\qquad A_k=\begin{pmatrix}t_2&t_2e^{ik}\\t_1&t_1\end{pmatrix},
\label{eq:Hssh}
\end{equation}
in the basis of sites $(1,2,3,4)$. Here $A_k^\dagger A_k=c+H_{\SSH}$ with $c=t_1^2+t_2^2$ and
\begin{equation}
H_{\SSH}=\begin{pmatrix}0&t_1^2+t_2^2e^{ik}\\t_1^2+t_2^2e^{-ik}&0\end{pmatrix},
\label{eq:Hparentssh}
\end{equation}
an SSH chain with hoppings $t_1^2$ and $t_2^2$ and energies $\pm E_k$, $E_k=(t_1^4+t_2^4+2t_1^2t_2^2\cos k)^{1/2}$. Its Zak phase is $\gamma_P=\pi$ for $t_1<t_2$ and $0$ for $t_1>t_2$. The residual block, $A_kA_k^\dagger=c+H_R$, is
\begin{equation}
H_R=\begin{pmatrix}t_2^2-t_1^2&t_1t_2(1+e^{ik})\\t_1t_2(1+e^{-ik})&t_1^2-t_2^2\end{pmatrix},
\label{eq:HRssh}
\end{equation}
a chain with uniform hopping and staggered potential $\pm(t_2^2-t_1^2)$. Its Bloch vector has a constant $z$ component and is therefore not planar. The child has four bands, $\pm\sqrt{c\pm E_k}$, and edge states at $\pm\sqrt c$ for $t_1<t_2$~\cite{Arkinstall2017,Marques2021b}. Since $d_P=d_R=2$, both sectors carry weight $w_P=w_R=1/2$ at all temperatures.

Figure~\ref{fig:ssh} compares the Uhlmann phases of the three states. The Uhlmann phase of the full child state [Fig.~\ref{fig:ssh}(a)] varies continuously in the whole $(t_1/t_2,T)$ plane. At $T\to0$ it takes the value given by Eq.~\eqref{eq:T0}, e.g., $\Phi_\U\to1.836$ at $t_1/t_2=0.6$, and it decays smoothly to zero at high temperature. It is positive for $t_1<t_2$ and small and negative for $t_1>t_2$, but it carries no quantized information about the parent topology. Its evaluation requires path ordering: the four-band connection does not commute at different $k$, and replacing $\Pop e^{\oint A_\U dk}$ by $e^{\oint A_\U dk}$ in a moving eigenbasis gives different and gauge-dependent values. For example, at $t_1/t_2=0.6$ and $T=0.3\,t_2$, we obtain $\Phi_\U=1.518$, whereas the unordered exponential gives $1.802$ or $-0.467$, depending on the phase convention of the eigenvectors. For the same reason, $\Phi_\U$ depends weakly on the base point: at these parameters it varies between $1.518$ and $1.651$ as $k_0$ runs over the BZ.

The parent-sector state [Fig.~\ref{fig:ssh}(b)] behaves qualitatively differently. Its Uhlmann phase is $\pi$ for $t_1<t_2$ below $T_c^P(t_1/t_2)$ and $0$ everywhere else, in agreement with Eq.~\eqref{eq:PhiUP}. The direct numerical transport of $\rho_P$ reproduces the analytical result to within the discretization error. The critical temperature (solid line) follows from Eqs.~\eqref{eq:Tc} and \eqref{eq:rPchiral}. It vanishes at the gap closing $t_1=t_2$ and reaches $T_c^P=0.4252\,t_2$ at $t_1=0$, which coincides with Eq.~\eqref{eq:TcFlat} for $\Omega=\sqrt2\,t_2$, since at $t_1=0$ the child bands are flat at $0$ and $\pm\sqrt2\,t_2$. The parent's own Gibbs state has a higher critical temperature (dashed line), which reaches $T_c^{\SSH}=0.7593\,t_2^2$ at $t_1=0$. The two differ because the thermal weights of the parent sector are set by the square-root energies $\sqrt{c\pm E_k}$. In this sense, the parent-sector Uhlmann phase is the finite-temperature counterpart of the statement that the square-root edge states inherit their topology from the parent \cite{Kremer2020,Marques2021b,Marques2021c}. It is quantized, it is computed from the four-band Gibbs state of the child, and its critical temperature is a property of the square-root model.

The residual-sector state [Fig.~\ref{fig:ssh}(c)] has a continuous, nonquantized Uhlmann phase, as expected from its nonplanar Bloch vector, which makes the connection~\eqref{eq:AU2} noncommuting. At $T\to0$, $\Phi_\U^R$ tends to the Berry phase of the upper residual band, and it vanishes at high temperature. It is exactly odd under exchange of the hoppings, $\Phi_\U^R(t_2,t_1;T)=-\Phi_\U^R(t_1,t_2;T)$. This follows from $H_R(t_2,t_1;k)=\sigma_xH_R^*(t_1,t_2;k)\sigma_x$, an antiunitary map at fixed $k$ that preserves the spectrum and conjugates the Uhlmann amplitude. The line cuts in Fig.~\ref{fig:ssh}(d) summarize the three behaviors at $t_1/t_2=0.6$: a continuous decay for the child and residual sectors, and a sharp jump from $\pi$ to $0$ at $T_c^P$ for the parent sector. The low-temperature values satisfy Eq.~\eqref{eq:T0}, $1.836=(\pi+0.530)/2$, where $0.530$ is the $T\to0$ residual phase. Both the child and residual phases also change if the residual sites are assigned to different unit cells, whereas $\Phi_\U^P$ involves only the parent sites and depends only on their convention, like the parent's Zak phase.

\section{Diamond chain}
\label{sec:diamond}

\begin{figure*}[t]
\centering
\includegraphics[width=\textwidth]{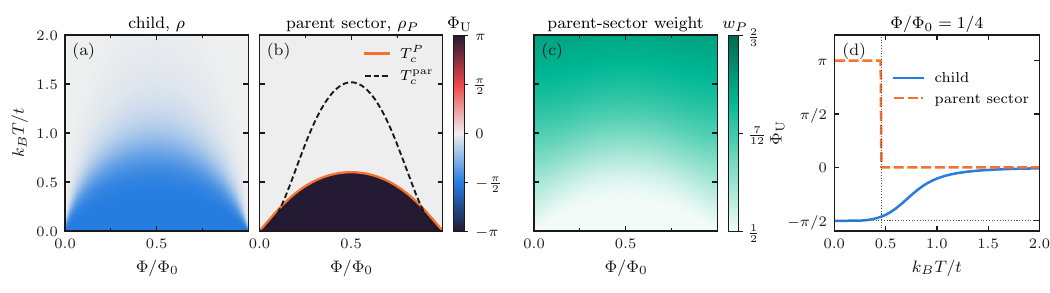}
\caption{Diamond chain as a function of the flux $\Phi/\Phi_0$ and temperature. (a) Uhlmann phase of the full child Gibbs state. (b) Uhlmann phase of the parent-sector state; the solid line is $T_c^P$, and the dashed line is the critical temperature $T_c^{\mathrm{par}}$ of the Gibbs state of the parent ladder. (c) Weight of the parent sector in the child Gibbs state, averaged over the BZ; the residual sector is one dimensional, and its Uhlmann phase is trivially zero. (d) Uhlmann phases at $\Phi/\Phi_0=1/4$; the horizontal dotted line marks $-\pi/2$ and the vertical one $T_c^P$. We use $N_k=400$ in (a) and $N_k=600$ in (d).}
\label{fig:diamond}
\end{figure*}

The diamond chain of Fig.~\ref{fig:lattices}(b) has spine sites A (residual) and two arm sites B and C (parent) per unit cell, with hopping $t$ and flux $\Phi$ per plaquette. \chg{A particle that hops anticlockwise around a plaquette, $\mathrm A_n\to\mathrm C_n\to\mathrm A_{n+1}\to\mathrm B_n\to\mathrm A_n$, acquires the Peierls phase $\varphi=2\pi\Phi/\Phi_0$, where $\Phi_0$ is the magnetic flux quantum, with $\varphi/4$ on each bond.} In the basis $(\mathrm A,\mathrm B,\mathrm C)$,
\begin{equation}
H(k)=-t\begin{pmatrix}0&a_k^*&b_k^*\\a_k&0&0\\b_k&0&0\end{pmatrix},\quad
\begin{aligned}a_k&=\chg{e^{-i\varphi/4}+e^{i(k+\varphi/4)}},\\ b_k&=\chg{e^{i\varphi/4}+e^{i(k-\varphi/4)}},\end{aligned}
\label{eq:Hdiamond}
\end{equation}
\chg{where the unit cell holds $\mathrm A_n$ and the arm sites $\mathrm B_n$ and $\mathrm C_n$ on its right.} The spectrum consists of a zero-energy flat band and two dispersive bands $\pm q_k$, with $q_k^2=4t^2[1+\cos(\varphi/2)\cos k]$. All bands become flat at $\Phi=\Phi_0/2$, the Aharonov-Bohm caging point~\cite{Vidal1998,Mukherjee2018,Kremer2020}. Here $Q=-t(a_k^*,b_k^*)$ maps the two-dimensional parent sector onto the one-dimensional residual sector. Hence $c+H_R=q_k^2$, and
\begin{equation}
\begin{aligned}
Q^\dagger Q&=\frac{q_k^2}{2}\big(1+\hat{\mathbf d}_k\cdot\bsig\big),\\
\mathbf d_k&\propto\big(\cos k+\cos\tfrac{\varphi}{2},\,0,\,\chg{-\sin k\sin\tfrac{\varphi}{2}}\big),
\end{aligned}
\label{eq:QQdiamond}
\end{equation}
with $c=2t^2$. The parent is a Creutz ladder~\cite{Creutz1999} [Fig.~\ref{fig:lattices}(b)] with a flat band at $-c$ and a dispersive band~\cite{SM}. Its Bloch vector lies in the $xz$ plane and winds once around the origin for $0<\Phi<\Phi_0$, so its Zak phase is $\gamma_P=\pi$ in the whole flux range. Since the parent eigenvalues of $Q^\dagger Q$ are $0$ and $q_k^2$, Eq.~\eqref{eq:rP} gives $g_-=1$ and
\begin{equation}
r_P=\tanh^2(\beta q_k/2).
\label{eq:rPdiamond}
\end{equation}

Figure~\ref{fig:diamond}(a) shows that the Uhlmann phase of the full child state is not quantized. As $T\to0$, it tends to $-\pi/2$ for all fluxes. This value is the Zak phase of the lowest diamond-chain band and follows from Eq.~\eqref{eq:T0}: the one-dimensional residual sector contributes only a multiple of $2\pi$ to $\gamma_R^{\max}$, so that $\Phi_\U(T\to0)=\gamma_P/2=\pi/2$ (mod $\pi$). \chg{The sign is set by the unit cell: since A carries half of the weight of this band, grouping $\mathrm A_n$ with the arm sites on its left shifts the Zak phase by $\pi$, to $+\pi/2$, and reverses the sign of the child phase at all temperatures. Reversing the flux, in contrast, amounts to exchanging B and C and leaves all Uhlmann phases unchanged~\cite{SM}.} At finite temperature the phase decays continuously to zero. In contrast, the parent-sector phase in Fig.~\ref{fig:diamond}(b) is quantized: it equals $\pi$ below a dome-shaped $T_c^P(\Phi)$ and $0$ above it. The critical temperature vanishes as $\Phi\to0,\Phi_0$, where the dispersive bands touch the flat band at \chg{$k=\pi$ and $k=0$, respectively}, and it is maximal at the caging point. There, $q_k=2t$ for all $k$, and Eq.~\eqref{eq:TcFlat} with $\Omega=2t$ gives $T_c^P=0.6014\,t$, in agreement with the numerical solution of Eq.~\eqref{eq:Tc}. The parent ladder's own Gibbs state, with $r=\tanh(\beta q_k^2/2)$, has the higher critical temperature $T_c^{\mathrm{par}}$ (dashed line), which equals $\chg{2t^2/\tanh^{-1}(\sqrt3/2)}=1.5187\,t^2$ at the caging point. 

Because the residual sector is one dimensional, $\rho_R=1$ and its Uhlmann phase is trivially zero. Figure~\ref{fig:diamond}(c) shows instead the probability $w_P$ of finding the thermal particle in the parent sector, i.e., of a successful postselection. At each $k$, $w_P=(1+\cosh\beta q_k)/(1+2\cosh\beta q_k)$, which increases from $1/2$ at $T\to0$ to $2/3$ at $T\to\infty$, the fraction of parent sites. The line cuts in Fig.~\ref{fig:diamond}(d), at $\Phi=\Phi_0/4$, show the continuous child phase starting at $-\pi/2$ and the quantized parent-sector phase jumping at $T_c^P$.

\section{Fourth-root SSH chain and Creutz ladder}
\label{sec:fourth}

\begin{figure*}[t]
\centering
\includegraphics[width=\textwidth]{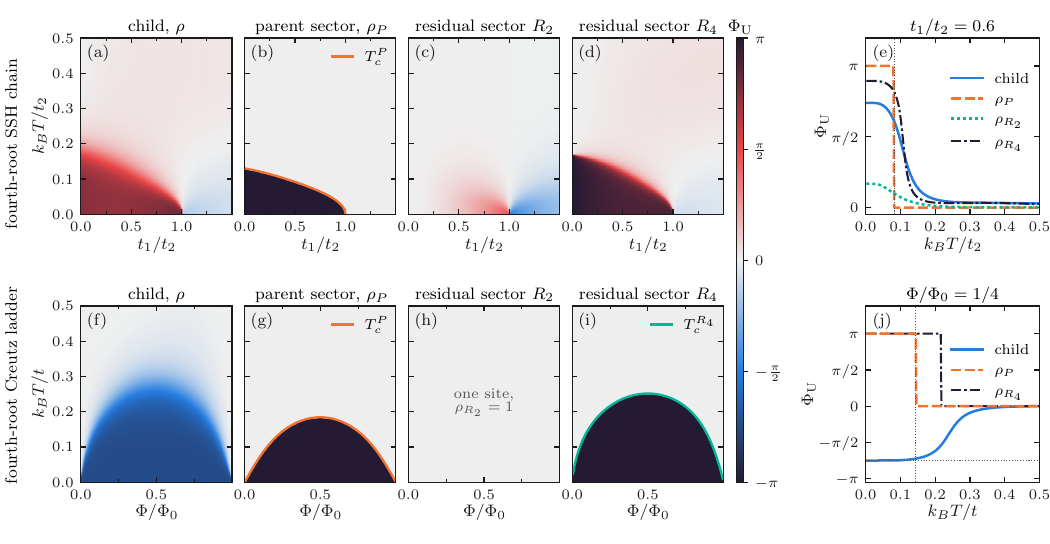}
\caption{Uhlmann phases of the fourth-root SSH chain (top row, $t_2=1$) and of the fourth-root Creutz ladder (bottom row, $t=1$). (a), (f) Full child Gibbs state. (b), (g) Parent-sector state, Eqs.~\eqref{eq:rhoPn} and \eqref{eq:W4}, from the analytical amplitude of Eq.~\eqref{eq:PhiU2}; the solid line is $T_c^P$. (c), (h) Inner residual sector $R_2$; in (h), it consists of the single site A, so that $\rho_{R_2}=1$ and $\Phi_\U=0$. (d), (i) Outer residual sector $R_4$; the line in (i) is the temperature $T_c^{R_4}$ at which its real Uhlmann amplitude vanishes. (e), (j) Uhlmann phases at $t_1/t_2=0.6$ and $\Phi/\Phi_0=1/4$, all from the numerical transport; the vertical dotted lines mark $T_c^P$, and the horizontal one in (j) marks $-3\pi/4$. We use $N_k=400$ in the maps and $N_k=600$ in (e) and (j), with $k_0=0$ and the unit cells of \chg{Fig.~S3} of the SM~\cite{SM}.}
\label{fig:fourth}
\end{figure*}

To test the fourth-root results of Sec.~\ref{sec:2n} in \chg{1D}, we apply the square-root construction once more to the chains of Secs.~\ref{sec:ssh} and \ref{sec:diamond}, see \chg{Fig.~S3} of the SM~\cite{SM}. Following Ref.~\cite{Marques2021b}, the fourth-root SSH chain is obtained by placing a site on every bond of the square-root SSH chain, coupled to both ends by $\sqrt{t_1}$ or $\sqrt{t_2}$, and by attaching two dangling sites to every site of the square-root chain, so that each of these sites has two couplings $\sqrt{t_1}$ and two couplings $\sqrt{t_2}$. The unit cell has $16$ sites, and the $12\times4$ block $G$ that couples the new sites to the old ones satisfies \chg{$G^\dagger G=c_2-H$}, where $H$ is the square-root Hamiltonian of Eq.~\eqref{eq:Hssh} and $c_2=2(t_1+t_2)$\chg{; the global sign of $H$ is immaterial, because a $k$-independent unitary reverses it}. The parent is the SSH chain of Eq.~\eqref{eq:Hparentssh}, with $c_1=t_1^2+t_2^2$, and the sectors are $P$ (sites $3,4$), $R_2$ (sites $1,2$), and $R_4$ (the $12$ new sites). Since the diamond chain is the square root of a Creutz ladder, its own square root is a fourth-root Creutz ladder. We construct it as in Ref.~\cite{Marques2023}, by placing a site on each of the four bonds of a diamond plaquette, coupled by $\sqrt t$ to the spine site A and by $\sqrt{2t}$ to the arm site B or C, with an equal share of the Peierls phase on each coupling. Because A has four bonds and B and C have two, all three acquire the on-site energy $c_2=4t$ without dangling sites, and \chg{$G^\dagger G=c_2-H$}, where $H$ is now a diamond chain with hopping $\sqrt2\,t$ and its parent a Creutz ladder with $c_1=4t^2$. The unit cell has seven sites, with $P=\{\mathrm B,\mathrm C\}$, $R_2=\{\mathrm A\}$, and the four bond sites in $R_4$. Aharonov-Bohm caging survives the construction~\cite{Marques2023}: at $\Phi=\Phi_0/2$ all seven bands are flat, at the energies $0$, $\pm2\sqrt t$, and $\pm[(4\pm2\sqrt2)t]^{1/2}$. Each new site belongs to the unit cell of its neighbor in the parent sector (site $3$ or $4$, B or C), and each dangling site to the cell of the site that carries it. We set $t_2=1$ and $t=1$.

Figure~\ref{fig:fourth} shows the Uhlmann phases of the child states and of all sectors. In both chains, the parent-sector phase is quantized, as predicted by Eqs.~\eqref{eq:PhiU2} and \eqref{eq:W4} with $r=(W_+^{(2)}-W_-^{(2)})/(W_+^{(2)}+W_-^{(2)})$. It equals $\pi$ below $T_c^P$ and $0$ above [Figs.~\ref{fig:fourth}(b) and \ref{fig:fourth}(g)], and the numerical transport of the projected child state agrees with the analytical amplitude.
The critical temperatures are roughly three to five times lower than in the square-root chains of Figs.~\ref{fig:ssh} and \ref{fig:diamond}. For the fourth-root SSH chain, $T_c^P$ reaches $0.1303$ at $t_1=0$, compared with $0.4252$ for the square-root chain, and for the fourth-root Creutz ladder it reaches $0.1843$ at the caging point, compared with $0.6014$ for the diamond chain. Both maxima are flat-band limits, in which $r$ does not depend on $k$ and Eq.~\eqref{eq:Tc} reduces to $W_+^{(2)}/W_-^{(2)}=(2+\sqrt3)^2$, the condition that also yields Eq.~\eqref{eq:TcFlat}, for which $W_+/W_-=\cosh(\beta\Omega)$. With $W_-^{(2)}=\cosh(\beta\sqrt{c_2})$, this gives
\begin{equation}
T_c^P\simeq\frac{\sqrt{c_2+\Omega}-\sqrt{c_2}}{\ln\big[2(2+\sqrt3)^2\big]},
\label{eq:TcFlat4}
\end{equation}
where $\Omega$ is the flat-band energy of the inner square-root chain, $\Omega=\sqrt2$ for the SSH chain at $t_1=0$ and $\Omega=2\sqrt2$ for the Creutz ladder at $\Phi=\Phi_0/2$. Equation~\eqref{eq:TcFlat4} agrees with the exact values to within $10^{-4}$. Its numerator is the gap between the highest child levels that descend from the two parent bands, which takes the place of $\Omega$ in Eq.~\eqref{eq:TcFlat}.

In the fourth-root SSH chain, the child state and both residual sectors have continuous phases [Figs.~\ref{fig:fourth}(a), \ref{fig:fourth}(c), and \ref{fig:fourth}(d)], which drop rapidly around $T\approx0.1$--$0.2$ and then decay slowly; their amplitudes remain finite for $t_1>0$ away from $t_1=t_2$~\cite{SM}. The sector $R_2$ has the eigenvectors of $H_R$ in Eq.~\eqref{eq:HRssh}, and its phase tends to the same Berry phase as in the square-root chain, e.g., $0.530$ at $t_1/t_2=0.6$. The zero-temperature rule of Eq.~\eqref{eq:T0} applies at each root level. At the outer level, with the square-root chain as the parent, it reads
\begin{equation}
\Phi_\U(T\to0)=\tfrac12\big[\Phi_\U^{(2)}(T\to0)+\gamma_{R_4}^{\max}\big]\quad(\mathrm{mod}\ \pi),
\label{eq:T04}
\end{equation}
where $\Phi_\U^{(2)}(T\to0)$ is the zero-temperature phase of the square-root child and $\gamma_{R_4}^{\max}$ the Berry phase of the highest $R_4$ band. At $t_1/t_2=0.6$, $\frac12(1.836+2.811)=2.323$, as found numerically [Fig.~\ref{fig:fourth}(e)].

In the fourth-root Creutz ladder, the child phase tends to $-3\pi/4$ at all fluxes [Fig.~\ref{fig:fourth}(f)], in agreement with Eq.~\eqref{eq:T04} for $\Phi_\U^{(2)}(T\to0)=-\pi/2$ (Sec.~\ref{sec:diamond}) and $\gamma_{R_4}^{\max}=\pi$, and decays continuously. The sector $R_2$ is a single site and is trivial. The sector $R_4$, in contrast, has a quantized phase, which drops from $\pi$ to $0$ at a temperature $T_c^{R_4}$ above $T_c^P$ [Fig.~\ref{fig:fourth}(i)], e.g., $T_c^{R_4}=0.2164$ and $T_c^P=0.1443$ at $\Phi=\Phi_0/4$ [Fig.~\ref{fig:fourth}(j)]. This quantization is not a consequence of the square-root structure but of a symmetry. The mirror reflection through the B and C sites of a plaquette, combined with complex conjugation, maps $GG^\dagger$ onto itself at each $k$ through a $k$-independent permutation of the bond sites, which makes the Uhlmann amplitude of $\rho_{R_4}$ real~\cite{SM}. Its value depends on the unit cell: if each bond site is assigned to the cell of its A neighbor, $\Phi_\U^{R_4}$ vanishes at low temperature and the child phase tends to $-\pi/4$, again in agreement with Eq.~\eqref{eq:T04}~\cite{SM}. The parent-sector phase and $T_c^P$ do not depend on this choice. At the fourth-root level, as at the square-root level, the parent sector is thus the one that carries the inherited topology in a quantized form that is insensitive to the embedding of the added sites.

\section{Square-root and fourth-root Haldane models}
\label{sec:haldane}

\begin{figure*}[t]
\centering
\includegraphics[width=\textwidth]{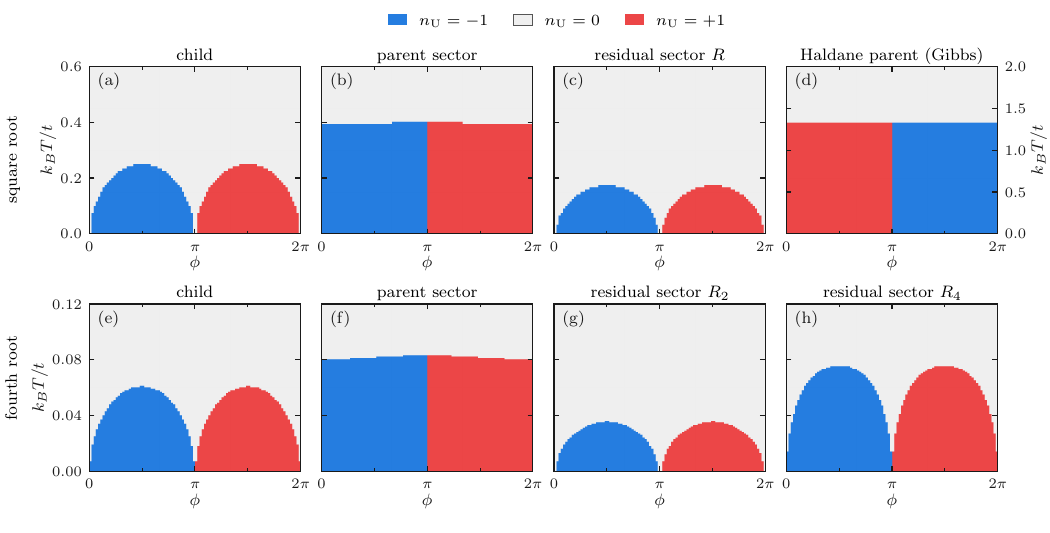}
\caption{Uhlmann numbers of the square-root (top row) and fourth-root (bottom row) Haldane models as a function of the Haldane phase $\phi$ and temperature, for $t=1$, $\lambda=0.2/(3\sqrt3)$, and $M=0$. (a) Full child state of the square-root model. (b) Parent sector. (c) Residual sector. (d) Gibbs state of the Haldane parent itself, shown for reference on a different temperature scale. (e) Full child state of the fourth-root model. (f) Parent sector. (g) Inner residual sector $R_2$. (h) Outer residual sector $R_4$. Blue, gray, and red denote $n_\U=-1$, $0$, and $+1$, respectively. We use $24\times36$ momenta and the unit cells specified in the SM~\cite{SM}.}
\label{fig:haldane}
\end{figure*}

As a \chg{2D} example, we take the Haldane model~\cite{Haldane1988} with nearest-neighbor hopping $t$, next-nearest-neighbor hopping $\lambda e^{\pm i\phi}$, and no sublattice mass \chg{($M=0$, where $\pm M$ are the on-site energies of the two sublattices)}, as the parent. Its Chern number is $\pm1$ for $0<\phi<\pi$ and $\pi<\phi<2\pi$, respectively. The square-root Haldane model~\cite{Ezawa2020,Marques2021c} is obtained by decorating every nearest-neighbor bond of the honeycomb lattice with a site coupled by $\sqrt t$, and every next-nearest-neighbor bond with a site coupled by $\sqrt\lambda e^{\pm i\phi/2}$. This gives $d_P=2$ and $d_R=9$, with $Q^\dagger Q=c_1+H_P$ and $c_1=3t+6\lambda$. The fourth-root model~\cite{Marques2021c} results from applying the same procedure to the square-root lattice, with hoppings $t^{1/4}$ and $\lambda^{1/4}e^{\pm i\phi/4}$, plus dangling sites that equalize the on-site energies. It has $27$ additional sites per unit cell (sector $R_4$) and satisfies $G^\dagger G=c_2+H_{\sqrt{}}$, with $c_2=3\sqrt t+6\sqrt\lambda$ and $H_{\sqrt{}}\equiv H_1$ the square-root Hamiltonian; see Ref.~\cite{SM} for details. We set $t=1$ and $\lambda=0.2/(3\sqrt3)$, so that the parent gap is $0.4$ at $\phi=\pi/2$. The thermal states of the sectors follow from Eqs.~\eqref{eq:rhoPR}, \eqref{eq:rhoPn}, and \eqref{eq:W4}.

Figure~\ref{fig:haldane} shows the Uhlmann numbers of all sectors, computed through Eq.~\eqref{eq:nU}. Being windings, they are integers wherever they are defined, and $n_\U(2\pi-\phi)=-n_\U(\phi)$. The nontrivial result is that both the parent and the residual sectors, at each root level, carry the inherited topology, $n_\U\neq0$, up to finite critical temperatures. In the \chg{1D} chains of Secs.~\ref{sec:ssh}--\ref{sec:fourth}, by contrast, only the parent sector is quantized by the square-root structure. As $T\to0$, all sectors of the square-root and fourth-root models give $n_\U=-1$ for $0<\phi<\pi$, the Chern number of the upper parent band, whereas the parent's own Gibbs state gives $n_\U=+1$ [Fig.~\ref{fig:haldane}(d)], the Chern number of the lower band. This sign difference reflects the inverted populations of Sec.~\ref{sec:block} and the bundle isomorphisms of Sec.~\ref{sec:T0}. The equality of the residual and parent Chern numbers is the zero-temperature statement, found for $2^n$-root decorated lattices, that the residual bands replicate the topology of the parent~\cite{Marques2023}. \chg{At finite temperature, the Uhlmann numbers show that this replication survives in a weaker form: both sectors retain the same nonzero $n_\U$ up to finite, but different, critical temperatures, above which each becomes trivial. Since the two sectors share the thermal weights of their paired bands but not their eigenvectors, the critical temperatures are not fixed by the topology alone.}

The critical temperatures differ between sectors. For the square-root model, the parent-sector $T_c$ is about $0.39$--$0.40$ and nearly independent of $\phi$. The child and residual sectors have dome-shaped regions that vanish at $\phi=0,\pi$, with maxima of about $0.25$ and $0.18$ near $\phi=\pi/2$. The parent Gibbs state has a $\phi$-independent $T_c\approx1.33$. The flat $T_c$ of the parent-derived states has a \chg{1D} origin. On the loop $k_x=0$, the $z$ component of the Haldane Bloch vector vanishes identically for $M=0$, so the Uhlmann phase along that loop is quantized by Eq.~\eqref{eq:PhiU2}. Its amplitude vanishes at a temperature that depends only on the nearest-neighbor dispersion. For the parent's Gibbs state, the $\phi$-dependent term proportional to the identity cancels exactly. For the parent-sector state, it enters only weakly through $g_\pm$. Numerically, the zero of the Uhlmann amplitude that changes $n_\U$ is indeed located at $k_x=0$. For the fourth-root model, all critical temperatures are reduced, consistent with the larger energy scale $c_2$ that enters the weights in Eq.~\eqref{eq:W4} relative to the parent gap. The parent sector again has the highest and nearly $\phi$-independent critical temperature, $T_c\approx0.08$, compared with maxima of about $0.076$ for $R_4$, $0.062$ for the child, and $0.037$ for $R_2$ near $\phi=\pi/2$.

The values of $T_c$ quoted above refer to the unit cells defined in the SM~\cite{SM}. As noted in Sec.~\ref{sec:uhlmann}, the Uhlmann phase of each $k_y$ loop depends on the choice of unit cell, and so do the temperatures at which its amplitude vanishes. This dependence is already present for the Gibbs state of the Haldane parent: displacing sublattice B by a lattice vector with a component along the loop direction changes its $T_c$ at $\phi=\pi/2$ from $1.33$ to $0.76$ or $2.52$, and the parent-sector $T_c$ from $0.40$ to $0.21$ or $0.74$~\cite{SM}. Since $\rho_P$ involves only the parent sites, it does not depend on how the decorating sites are assigned to unit cells. In contrast, $\rho_R$ depends only on the convention for the residual sites, and the child state depends on both. Reassigning a single decorating site changes the residual-sector $T_c$ from $0.18$ to values between $0.10$ and $0.55$ in our tests. The low-temperature Uhlmann numbers, which equal Chern numbers, are independent of all these choices. Hence, once the Bloch convention of the parent is fixed, the parent-sector Uhlmann number and its critical temperature are determined by $H_P$ and $c$ alone and are insensitive to the embedding of the decorating sites, which is not the case for the child and residual sectors.

\section{Noninteracting fermions at finite chemical potential}
\label{sec:fermions}

\begin{figure*}[t]
\centering
\includegraphics[width=\textwidth]{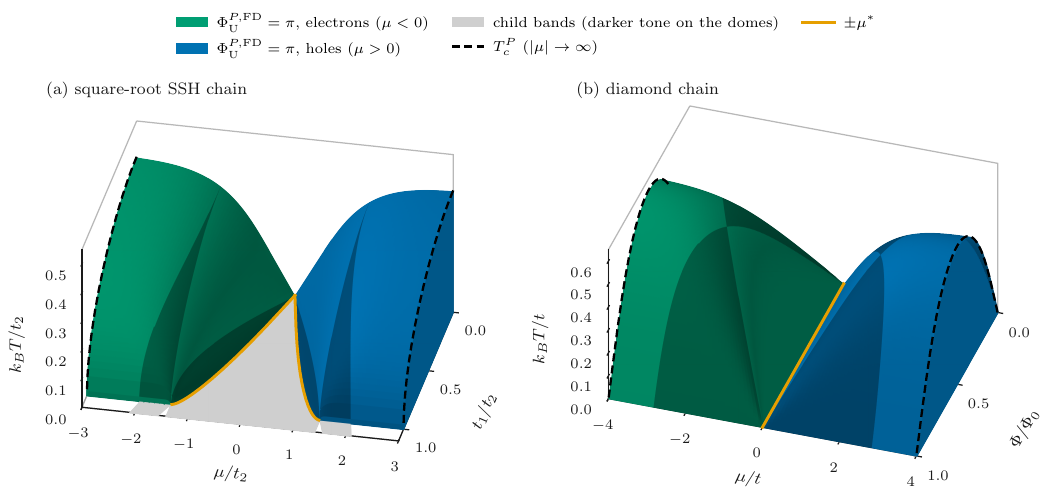}
\caption{\chg{Uhlmann phase $\Phi_\U^{P,\mathrm{FD}}$ of the parent sector of noninteracting fermions, Eq.~\eqref{eq:rhoPFD}, as a function of the chemical potential $\mu$, the temperature $T$, and (a) the hopping ratio $t_1/t_2$ of the square-root SSH chain or (b) the flux $\Phi/\Phi_0$ of the diamond chain. The phase is $\pi$ inside the domes and $0$ elsewhere. The carriers are particles for $\mu<0$ (electron domes) and holes for $\mu>0$ (hole domes), and the two domes are mirror images of each other, as per Eq.~\eqref{eq:holes}. A darker tone marks the values of $\mu$ inside a child band. The gray floor marks the child bands outside the domes: the trivial window $|\mu|<|\mu^*|$ inside the inner bands of the square-root SSH chain and, for $t_1>t_2$, where its parent is trivial, all of its bands. Orange lines: $\pm\mu^*$, as defined in Eq.~\eqref{eq:mustar}, where $T_c^{\mathrm{FD}}$ vanishes; $\mu^*=0$ for the diamond chain. Dashed lines: critical temperature $T_c^P$ of the single-particle parent-sector state, which $T_c^{\mathrm{FD}}$ approaches as $|\mu|\to\infty$, drawn on the walls $|\mu|=3t_2$ and $|\mu|=4t$. 
	}}
\label{fig:fddomes}
\end{figure*}

\begin{figure*}[t]
\centering
\includegraphics[width=\textwidth]{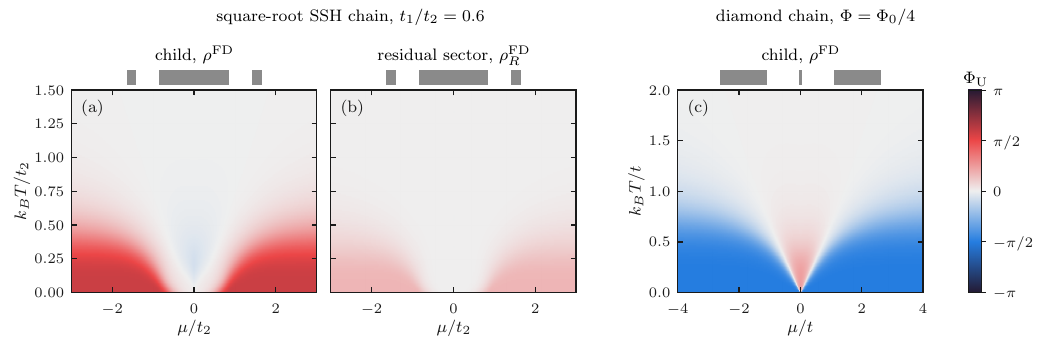}
\caption{\chg{Uhlmann phases of the nonquantized states of noninteracting fermions as a function of $\mu$ and $T$: (a) child state $\rho^{\mathrm{FD}}=C/\Tr C$ and (b) residual-sector state $\rho_R^{\mathrm{FD}}=C_R/\Tr C_R$ of the square-root SSH chain at $t_1/t_2=0.6$, and (c) child state of the diamond chain at $\Phi=\Phi_0/4$, whose 1D residual sector is trivial. The carriers are holes for $\mu>0$, so the maps are even in $\mu$. The gray bars above the maps mark the child bands, with the zero-energy flat band of the diamond chain shown as a line. The parent-sector phases at the same parameters are the corresponding cuts of Fig.~\ref{fig:fddomes}. We use $N_k=400$, $k_0=0$, and the cyclic color scale of Fig.~\ref{fig:ssh}.}}
\label{fig:fdmaps}
\end{figure*}

Sections~\ref{sec:sqrt}--\ref{sec:haldane} consider the thermal state of a single particle, Eq.~\eqref{eq:gibbs}, which does not depend on the chemical potential. We now turn to a grand-canonical ensemble of noninteracting fermions with the Bloch Hamiltonian~\eqref{eq:Hsqrt}, at temperature $T$ and chemical potential $\mu$. Its parent sector again carries a quantized Uhlmann phase, which reduces to $\Phi_\U^P$ in the dilute limit and has a lower critical temperature at finite filling. Figures~\ref{fig:fddomes} and \ref{fig:fdmaps} show the results for the square-root SSH and diamond chains.

\subsection{Reduced state of the parent modes}
\label{sec:fdreduced}

Let $c_{k,i}$ annihilate a fermion with momentum $k$ in orbital $i$ of the unit cell. The many-body Hamiltonian is $\hat H=\sum_k\sum_{i,j}c_{k,i}^\dagger H_{ij}(k)\,c_{k,j}$, and the grand-canonical state $\hat\varrho=e^{-\beta(\hat H-\mu\hat N)}/\mathcal Z$ is a product over $k$ of Gaussian states. Each of them is fixed by its one-body correlation matrix,
\begin{equation}
C_{ij}(k)=\langle c_{k,j}^\dagger c_{k,i}\rangle,\qquad C(k)=n_F\big(H(k)-\mu\big),
\label{eq:corr}
\end{equation}
with $n_F(x)=1/(e^{\beta x}+1)$, because all higher correlation functions follow from $C$ by Wick's theorem. The second relation follows by expanding $c_{k,i}$ in the eigenmodes of $H(k)$, whose occupations are $n_F(E_n-\mu)$. We omit the label $k$ below.

The single-particle Hilbert space $\mathcal H_P\oplus\mathcal H_R$ is a direct sum, and the map $\rho\mapsto\rho_P$ of Sec.~\ref{sec:block} is a postselection [remark (iii)]. The Fock space, in contrast, factorizes, $\mathcal F(\mathcal H_P\oplus\mathcal H_R)\cong\mathcal F(\mathcal H_P)\otimes\mathcal F(\mathcal H_R)$, once the parent modes are ordered before the residual ones. The state of the parent modes is then a genuine partial trace, $\hat\varrho_P=\Tr_R\hat\varrho$, which does not depend on the ordering because $\hat\varrho$ conserves the fermion parity. By Wick's theorem, the expectation value of any product of parent operators is a sum of products of the contractions $\langle c_j^\dagger c_i\rangle$ with $i,j\in P$, i.e., of entries of the parent block $C_P$ of $C$. The Gaussian state on $\mathcal F(\mathcal H_P)$ proportional to $\exp(-\sum_{i,j\in P}c_i^\dagger h_{ij}c_j)$, with $h=\ln(C_P^{-1}-1)$, has the correlation matrix $(e^h+1)^{-1}=C_P$ and therefore the same expectation values. Since a state is determined by its expectation values, $\hat\varrho_P$ is this Gaussian state, and it is fully characterized by $C_P$, whose eigenvalues lie in $(0,1)$ for $T>0$.

As in Eq.~\eqref{eq:expH}, the even part of any function of $H$ is a function of $H^2$ and is therefore block diagonal, whereas its odd part is block off-diagonal~\cite{SM}. Splitting $n_F(x-\mu)$ into its even and odd parts in $x$ thus gives the diagonal blocks of $C$, which we denote by $C_P$ and $C_R$,
\begin{equation}
C_P=\zeta\big(\sqrt{c+H_P}\big),\qquad C_R=\zeta\big(\sqrt{c+H_R}\big),
\label{eq:CPR}
\end{equation}
with
\begin{equation}
\begin{aligned}
\zeta(\varepsilon)&=\tfrac12\big[n_F(\varepsilon-\mu)+n_F(-\varepsilon-\mu)\big]\\
&=\frac{\cosh\beta\varepsilon+e^{\beta\mu}}{2(\cosh\beta\varepsilon+\cosh\beta\mu)}.
\end{aligned}
\label{eq:zeta}
\end{equation}
The closed form follows from $n_F(x)=\frac12[1-\tanh(\beta x/2)]$, $\tanh a-\tanh b=\sinh(a-b)/(\cosh a\cosh b)$, and $2\cosh a\cosh b=\cosh(a+b)+\cosh(a-b)$. Since $\zeta$ is even and analytic on the real axis, $\zeta(\sqrt x)$ is a well-defined function of $x\geq0$, including the zero modes of $Q^\dagger Q$, for which $\zeta(0)=n_F(-\mu)$. Like $\rho_P$, $C_P$ is a function of $H_P$ alone: it has the parent eigenvectors and the eigenvalues $\zeta(\varepsilon_n)$, $\varepsilon_n=\sqrt{c+E_n}$, in place of $\cosh(\beta\varepsilon_n)$. The eigenvalue $\zeta(\varepsilon_n)$ is the mean occupation of the two child levels $\pm\varepsilon_n$, each of which has weight $1/2$ in the parent sector. We use three limits:
\begin{enumerate}
\item[(i)] For $\mu\to-\infty$ at fixed $T$, $\zeta(\varepsilon)=e^{\beta\mu}\cosh\beta\varepsilon+O(e^{2\beta\mu})$. Then $C\simeq e^{\beta\mu}e^{-\beta H}$, and $C_P$ is proportional to $\cosh(\beta\sqrt{c+H_P})$, as in Eq.~\eqref{eq:rhoPR}.
\item[(ii)] At $\mu=0$, $\zeta\equiv\frac12$ at all temperatures, so that $C_P$ and $C_R$ are multiples of the identity.
\item[(iii)] For $\mu<0$ and $T\to0$, $\zeta(\varepsilon)\to\frac12\Theta(\varepsilon-|\mu|)$, since the level $-\varepsilon$ is occupied if $\varepsilon>|\mu|$ and the level $+\varepsilon$ is empty.
\end{enumerate}

\subsection{Normalization and minority carriers}
\label{sec:fdnorm}

We characterize $\hat\varrho_P$ by its one-body density matrix normalized per particle,
\begin{equation}
\rho_P^{\mathrm{FD}}=\frac{C_P}{\Tr C_P},
\label{eq:rhoPFD}
\end{equation}
where $\Tr C_P=\langle\hat N_P\rangle$ is the mean number of fermions in the parent sector at the given $k$. For a single-particle operator $O$ on $\mathcal H_P$, with second-quantized form $\hat O=\sum_{i,j\in P}c_i^\dagger O_{ij}c_j$, $\Tr(\rho_P^{\mathrm{FD}}O)=\langle\hat O\rangle/\langle\hat N_P\rangle$ is the mean value of $O$ per fermion in the parent sector. In the dilute limit (i), \chg{where the probability of finding more than one fermion among the $d=d_P+d_R$ modes at a given $k$ is negligible}, this is the state of the particle conditioned on finding it in the parent sector, which is how $\rho_P$ is defined in Sec.~\ref{sec:block}, and indeed $\rho_P^{\mathrm{FD}}\to\rho_P$. The child and residual-sector states are defined in the same way, $\rho^{\mathrm{FD}}=C/\Tr C$ and $\rho_R^{\mathrm{FD}}=C_R/\Tr C_R$. They have the eigenvectors of $H$ and $H_R$, as $\rho$ and $\rho_R$ do, but different weights.

For $\mu>0$, most levels are occupied, and the minority carriers are holes, with the correlation matrix $1-C$. The sublattice operator $\Gamma=\Pi_P-\Pi_R$ anticommutes with $H$, so that $\Gamma\,n_F(H+\mu)\,\Gamma=n_F(\mu-H)=1-n_F(H-\mu)$, i.e.,
\begin{equation}
\begin{gathered}
1-C(\mu)=\Gamma\,C(-\mu)\,\Gamma,\\
\big[1-C(\mu)\big]_P=C_P(-\mu),\qquad\big[1-C(\mu)\big]_R=C_R(-\mu).
\end{gathered}
\label{eq:holes}
\end{equation}
The hole states at $\mu$ are thus the particle states at $-\mu$, up to the $k$-independent unitary $\Gamma$, which leaves the Uhlmann amplitude unchanged. We take particles as the carriers for $\mu<0$ and holes for $\mu>0$. All Uhlmann phases are then even functions of $\mu$, and it suffices to consider $\mu<0$. For the diagonal blocks, Eq.~\eqref{eq:holes} states that $1-\zeta$ follows from $\zeta$ by $\mu\to-\mu$, as Eq.~\eqref{eq:zeta} confirms.

\subsection{Two-band parents}
\label{sec:fdtwoband}

For a two-band parent, $H_P=f_k+\mathbf d_k\cdot\bsig$, Eq.~\eqref{eq:CPR} gives $\rho_P^{\mathrm{FD}}=\frac12(1+r_{\mathrm{FD}}\,\hat{\mathbf d}_k\cdot\bsig)$ with
\begin{equation}
r_{\mathrm{FD}}=\frac{\zeta_+-\zeta_-}{\zeta_++\zeta_-},\qquad\zeta_\pm=\zeta(\varepsilon_\pm),
\label{eq:rFD}
\end{equation}
where $\varepsilon_\pm=\sqrt{c+f_k\pm|\mathbf d_k|}$ are the child energies. This is Eq.~\eqref{eq:rP} with $g_\pm=\cosh\beta\varepsilon_\pm$ replaced by $\zeta_\pm$. For a planar $\hat{\mathbf d}_k$, $\rho_P^{\mathrm{FD}}$ is a planar two-band state at every $\mu$ and $T$, and Eqs.~\eqref{eq:PhiU2} and \eqref{eq:Tc} apply with $r=r_{\mathrm{FD}}$. The phase $\Phi_\U^{P,\mathrm{FD}}$ is therefore quantized and independent of the base point. Like $C_P$, it depends only on $H_P$ and $c$, and not on how the residual sites are assigned to unit cells. Only $r^2$ enters, so the sign of $r$ is irrelevant.

If $\theta_k$ is monotonic and winds once, as for both chains below, \chg{the winding number is $W=\pm1$, and $\theta$ runs from $\theta_0\equiv\theta_{k_0}$ to $\theta_0+2\pi W$ as $k$ traverses the BZ. We then change the integration variable in Eq.~\eqref{eq:PhiU2} from $k$ to $\theta$, $\frac12\oint s\,\theta_k'\,\dd k=\frac12\int_{\theta_0}^{\theta_0+2\pi W}s\,\dd\theta=\pi W\langle s\rangle_\theta$, with $s=\sqrt{1-r^2}$ and the angular average $\langle s\rangle_\theta=\frac{1}{2\pi}\int_0^{2\pi}s\,\dd\theta$. The Zak phase is $\gamma=\pi W=\pi$ (mod $2\pi$), so that $\cos\gamma=-1$ for either sign of $W$, and the Uhlmann amplitude is $\cos\alpha=\cos\gamma\,\cos(\pi W\langle s\rangle_\theta)=-\cos(\pi\langle s\rangle_\theta)$. The phase is thus} $\pi$ for $\langle s\rangle_\theta<\frac12$ and $0$ for $\langle s\rangle_\theta>\frac12$, and the critical condition~\eqref{eq:Tc} becomes
\begin{equation}
\big\langle\sqrt{1-r^2}\,\big\rangle_\theta=\tfrac12.
\label{eq:Tcavg}
\end{equation}
If $r$ does not depend on $\theta$, Eq.~\eqref{eq:Tcavg} gives $r=\sqrt3/2$, i.e., $\zeta_-/\zeta_+=(2-\sqrt3)^2$. For the flat-band weights of Eq.~\eqref{eq:TcFlat}, $g_-/g_+=1/\cosh\beta\Omega$, this is $\cosh\beta\Omega=(2+\sqrt3)^2$.

\subsection{Bounds and dependence on the chemical potential}
\label{sec:fdbounds}

Let $\mu<0$, and write $y=\cosh\beta\varepsilon$ and $y_\pm=\cosh\beta\varepsilon_\pm$, so that $\zeta=(y+e^{\beta\mu})/[2(y+\cosh\beta\mu)]$ by Eq.~\eqref{eq:zeta}. Then
\begin{equation}
\begin{aligned}
\frac{\partial\ln\zeta}{\partial y}&=\frac{\sinh\beta|\mu|}{(y+e^{\beta\mu})(y+\cosh\beta\mu)}>0,\\
\frac{\partial\ln(\zeta/y)}{\partial y}&=-\frac{e^{\beta\mu}}{y(y+e^{\beta\mu})}-\frac{1}{y+\cosh\beta\mu}<0.
\end{aligned}
\label{eq:dzeta}
\end{equation}
Hence $\zeta$ increases with $y$, whereas $\zeta/y$ decreases. \chg{For $|\mathbf d_k|>0$, where $y_+>y_-$, this gives $\zeta_+>\zeta_-$ and $\zeta_+/y_+<\zeta_-/y_-$, respectively, and therefore $1<\zeta_+/\zeta_-<y_+/y_-$. Both polarizations are the same function of these ratios, $\xi(x)=(x-1)/(x+1)$: dividing the numerator and denominator of Eq.~\eqref{eq:rFD} by $\zeta_-$, and those of Eq.~\eqref{eq:rP}, where $g_\pm=y_\pm$, by $y_-$, we obtain $r_{\mathrm{FD}}=\xi(\zeta_+/\zeta_-)$ and $r_P=\xi(y_+/y_-)$. Since $\xi'(x)=2/(x+1)^2>0$, $\xi$ preserves the order of the ratios, $\xi(1)<\xi(\zeta_+/\zeta_-)<\xi(y_+/y_-)$. With $\xi(1)=0$, this gives}
\begin{equation}
0<r_{\mathrm{FD}}<r_P
\label{eq:bound}
\end{equation}
\chg{at every $T>0$ and, for a gapped parent, at every $k$}. Consequently, $\sqrt{1-r_{\mathrm{FD}}^2}>\sqrt{1-r_P^2}$ at every $k$. Since $r_P$ decreases with $T$ at every $k$~\cite{SM}, $\langle\sqrt{1-r_P^2}\rangle_\theta\geq\frac12$ for $T\geq T_c^P$, and the same average for $r_{\mathrm{FD}}$ exceeds it. Therefore, $\Phi_\U^{P,\mathrm{FD}}=0$ for all $T\geq T_c^P$\chg{, and any transition of $\Phi_\U^{P,\mathrm{FD}}$ occurs below $T_c^P$}: Pauli blocking lowers the critical temperature, $T_c^{\mathrm{FD}}(\mu)<T_c^P$.

The dependence on $\mu$ follows from
\begin{equation}
\frac{\partial^2\ln\zeta}{\partial\mu\,\partial y}=-\frac{\beta e^{\beta\mu}}{(y+e^{\beta\mu})^2}+\frac{\beta\sinh\beta\mu}{(y+\cosh\beta\mu)^2}<0,
\label{eq:dmu}
\end{equation}
valid for $\mu<0$. Thus $\partial_\mu\ln\zeta$ decreases with $y$, and $\partial_\mu\ln(\zeta_-/\zeta_+)>0$. At fixed $T$, $\zeta_-/\zeta_+$ decreases and $r_{\mathrm{FD}}$ increases at every $k$ as $\mu$ decreases\chg{, so that the average in Eq.~\eqref{eq:Tcavg} decreases}. If $\Phi_\U^{P,\mathrm{FD}}=\pi$ at $(\mu,T)$, it is therefore also $\pi$ at $(\mu',T)$ for every $\mu'<\mu$: the region in which the phase is $\pi$ grows monotonically as $\mu$ decreases. \chg{At $T=T_c^{\mathrm{FD}}(\mu)$, the average equals $\frac12$ at $\mu$ and is smaller than $\frac12$ at $\mu'$. Hence $T_c^{\mathrm{FD}}(\mu')>T_c^{\mathrm{FD}}(\mu)$ for $\mu'<\mu$, i.e., the critical temperature increases monotonically as $\mu$ decreases,} and $T_c^{\mathrm{FD}}\to T_c^P$ as $\mu\to-\infty$, where $r_{\mathrm{FD}}\to r_P$ by limit (i). At $\mu=0$, $r_{\mathrm{FD}}=0$ by limit (ii), and the phase vanishes at all temperatures.

With particles as carriers also for $\mu\geq0$, one would instead have $2\zeta-1=\sinh(\beta\mu)/(\cosh\beta\varepsilon+\cosh\beta\mu)\geq0$, i.e., $\frac12\leq\zeta\leq1$. Then $|r_{\mathrm{FD}}|\leq\frac13$, $\langle s\rangle_\theta\geq\sqrt8/3>\frac12$, and the phase would be trivial for all $\mu\geq0$. This is why we use the minority carriers.

\subsection{Low and zero temperature}
\label{sec:fdlowT}

Let $\mu$ lie in the lower child gap, $-\min_k\varepsilon_+<\mu<-\max_k\varepsilon_-$, so that at $T=0$ the band $-\varepsilon_+$ is filled and all others are empty. For $T$ small compared with the distances from $\mu$ to the neighboring bands, $\zeta_+\simeq\frac12$ and $\zeta_-\simeq e^{\beta\mu}\cosh\beta\varepsilon_-$, so that
\begin{equation}
\begin{aligned}
r_{\mathrm{FD}}&\simeq\frac{1-2\zeta_-}{1+2\zeta_-}\simeq\tanh\frac{\beta|\mu|-\ln(2\cosh\beta\varepsilon_-)}{2}\\
&\simeq\tanh\frac{\beta(|\mu|-\varepsilon_-)}{2},
\end{aligned}
\label{eq:rlowT}
\end{equation}
where the last form holds for $\beta\varepsilon_-\gg1$. The single-particle state has instead $r_P\simeq\tanh[\beta(\varepsilon_+-\varepsilon_-)/2]$. The gap $\varepsilon_+-\varepsilon_-$ between the two child bands that enter $\rho_P$ is thus replaced by the distance $|\mu|-\varepsilon_-$ from $\mu$ to the empty band $-\varepsilon_-$. As $T\to0$, $r_{\mathrm{FD}}\to1$, $\rho_P^{\mathrm{FD}}$ tends to the highest parent band, as $\rho_P$ does, and $\Phi_\U^{P,\mathrm{FD}}\to\gamma_P$.

\textit{Gap closing.} For a chiral parent ($f_k=0$) whose gap closes, $|\mathbf d_k|\to0$ at some $k$, the lower child gap closes at $-\sqrt c$, around which $\varepsilon_\pm\simeq\sqrt c\pm\delta_k$, with $\delta_k=|\mathbf d_k|/(2\sqrt c)$. For $\mu=-\sqrt c$ and $T\ll\sqrt c$, $\zeta_\pm\simeq\frac12n_F(\mp\delta_k)$, so that $r_{\mathrm{FD}}\simeq\tanh(\beta\delta_k/2)$, whereas Eq.~\eqref{eq:rPchiral} gives $r_P\simeq\tanh(\beta\sqrt c)\tanh(\beta\delta_k)\simeq\tanh(\beta\delta_k)$. Hence $r_{\mathrm{FD}}(T)\simeq r_P(2T)$, and $T_c^{\mathrm{FD}}\simeq T_c^P/2$ near the gap closing. Numerically, the same ratio is approached for any $\mu$ inside the shrinking gap (Sec.~\ref{sec:fdssh}).

\textit{Zero temperature.} By limit (iii), $r_{\mathrm{FD}}\to0$ as $T\to0$ at the momenta where both lower child levels, $-\varepsilon_+$ and $-\varepsilon_-$, are occupied. Elsewhere, at most the level $-\varepsilon_+$ is occupied, $\zeta_-/\zeta_+\to0$, and $r_{\mathrm{FD}}\to1$. Hence $s$ tends to the indicator function of the set $K$ of momenta at which the band $-\varepsilon_-$ is occupied, and $\langle s\rangle_\theta=\Delta\theta_K/(2\pi)$, where $\Delta\theta_K$ is the angle swept by $\hat{\mathbf d}_k$ over $K$. The phase at $T\to0$ is $\pi$ if $\Delta\theta_K<\pi$ and $0$ if $\Delta\theta_K>\pi$. The domes end at the critical chemical potential $\mu^*$, at which $\Delta\theta_K=\pi$ and $T_c^{\mathrm{FD}}$ vanishes.

\subsection{Square-root SSH chain}
\label{sec:fdssh}

For the square-root SSH chain, $\varepsilon_\pm=\sqrt{c\pm E_k}$. \chg{The Bloch vector of the parent, Eq.~\eqref{eq:Hparentssh}, is $\mathbf d_k=E_k\hat{\mathbf d}_k$, with}
\begin{equation}
\begin{aligned}
\hat{\mathbf d}_k&=(\cos\theta_k,\sin\theta_k,0),\\
\cos\theta_k&=\frac{t_1^2+t_2^2\cos k}{E_k},\qquad\sin\theta_k=-\frac{t_2^2\sin k}{E_k}.
\end{aligned}
\label{eq:dhatssh}
\end{equation}
\chg{The vector $\mathbf d_k$ runs over a circle of radius $t_2^2$ centered at $d_x=t_1^2$ in the $d_xd_y$ plane. For $t_1<t_2$, this circle encloses the origin,} $\theta$ winds monotonically, and $|\mathbf d|=E(\theta)=t_1^2\cos\theta+\sqrt{t_2^4-t_1^4\sin^2\theta}$ decreases from \chg{$c=t_1^2+t_2^2$} at $\theta=0$ ($k=0$) to $t_2^2-t_1^2$ at \chg{$|\theta|=\pi$} ($k=\pi$). We use this form to evaluate Eq.~\eqref{eq:Tcavg}. The child bands are $\pm\varepsilon_+\in\pm[\sqrt2\,t_2,\sqrt{2c}]$ and $\pm\varepsilon_-\in\pm[0,\sqrt2\,t_1]$.

\chg{For $-\sqrt2\,t_1<\mu<0$, the chemical potential crosses the inner band $-\varepsilon_-$ at the Fermi momenta $\pm k_F$, defined by $\varepsilon_-(k_F)=|\mu|$. Since $\varepsilon_-=\sqrt{c-E_k}$ increases with $|k|$, this band is empty for $|k|<k_F$ and occupied for $|k|>k_F$. As $T\to0$, $s$ tends to $0$ at the empty momenta and to $1$ at the occupied ones (Sec.~\ref{sec:fdlowT}), so that only the empty momenta contribute to the angle $\alpha$ of Sec.~\ref{sec:uhlmann}. The Uhlmann amplitude $\cos\alpha$ then follows from}
\begin{equation}
\begin{aligned}
\alpha&=\frac12\oint(1-s)\,\theta_k'\,\dd k\to\frac12\int_{-k_F}^{k_F}\theta_k'\,\dd k=\theta_{k_F},\\
\cos\alpha&\to\cos\theta_{k_F}=\hat d_x(k_F)=\frac{t_1^2+t_2^2\cos k_F}{E_{k_F}},
\end{aligned}
\label{eq:alphakF}
\end{equation}
\chg{where we used $\theta_{-k}=-\theta_k$. The amplitude changes sign where $d_x$ vanishes, i.e., at $\cos k_F=-t_1^2/t_2^2$. There, $E_{k_F}=|d_y|=t_2^2|\sin k_F|=\sqrt{t_2^4-t_1^4}$, and the chemical potential $\mu=-\varepsilon_-(k_F)$ is}
\begin{equation}
\mu^*=-\sqrt{c-\sqrt{t_2^4-t_1^4}}.
\label{eq:mustar}
\end{equation}
\chg{Lowering $\mu$ moves $k_F$ toward $\pi$ and makes the amplitude negative. As $T\to0$, the phase is therefore $\pi$ for $\mu<\mu^*$ and $0$ for $\mu^*<\mu\leq0$, in agreement with the criterion of Sec.~\ref{sec:fdlowT}, since $\Delta\theta_K=2\pi-2|\theta_{k_F}|$. For $\mu\leq-\sqrt2\,t_1$, the inner band is empty, and Eq.~\eqref{eq:alphakF} holds with $k_F=\pi$, where $\hat d_x=-1$ for $t_1<t_2$.} Since $0<c-\sqrt{t_2^4-t_1^4}<2t_1^2$, $\mu^*$ lies inside the inner band. It ranges from $0$ at $t_1=0$, where the inner bands are flat at zero energy, to $-\sqrt2\,t_2$ at the gap closing; e.g., $\mu^*=-0.6535\,t_2$ at $t_1/t_2=0.6$. In the window $|\mu|<|\mu^*|$, the phase is trivial at all temperatures, as we verified numerically~\cite{SM}.

Figure~\ref{fig:fddomes}(a) shows the resulting domes. At fixed $t_1/t_2$, $T_c^{\mathrm{FD}}$ rises monotonically from zero at $\mu^*$ toward $T_c^P$ as $\mu\to-\infty$. At $t_1/t_2=0.6$, where $T_c^P=0.3348\,t_2$, we find $T_c^{\mathrm{FD}}=0.0358\,t_2$ at $\mu=-0.75\,t_2$, inside the inner band, $0.0808\,t_2$ at its lower edge, $\mu=-\sqrt2\,t_1$, $0.2002\,t_2$ at the edge-state energy $\mu=-\sqrt c$, and $0.2547\,t_2$ at the upper edge of the lowest band, $\mu=-\sqrt2\,t_2$. Near $\mu^*$, $T_c^{\mathrm{FD}}$ vanishes linearly.
At $\mu=-3\,t_2$, $T_c^{\mathrm{FD}}\geq0.9933\,T_c^P$ for all $t_1<t_2$. At $t_1=0$, where the child bands are flat at $0$ and $\pm\sqrt2\,t_2$ and $T_c^P=0.4252\,t_2$, we find $T_c^{\mathrm{FD}}=0.2851\,t_2$ at $\mu=-t_2$ and $0.3534\,t_2$ at $\mu=-\sqrt2\,t_2$. As $t_1\to t_2$, the lower gap and $T_c^P$ close, and $T_c^{\mathrm{FD}}/T_c^P\to\frac12$: at $t_1/t_2=0.999$, $T_c^P/2=0.00963\,t_2$, and $T_c^{\mathrm{FD}}=0.00995\,t_2$, $0.00972\,t_2$, and $0.00949\,t_2$ at $\mu=-\sqrt2\,t_2$, $-\sqrt c$, and $-\sqrt2\,t_1$, respectively. For $t_1>t_2$, $\theta$ stays within $|\theta|\leq\theta_{\max}=\chg{\sin^{-1}(t_2^2/t_1^2)}<\pi/2$, and each angle is reached at two momenta. Then $|\frac12\oint s\,\theta_k'\,\dd k|\leq\theta_{\max}<\pi/2$, and $\Phi_\U^{P,\mathrm{FD}}=0$ at all $\mu$ and $T$, as for $\Phi_\U^P$.

\subsection{Diamond chain}
\label{sec:fddiamond}

For the diamond chain, $\varepsilon_+=q_k$, and $\varepsilon_-=0$ belongs to the zero-energy flat band, which lies in the kernel of $Q$. Hence $\zeta_-=n_F(-\mu)$. The Bloch vector of Eq.~\eqref{eq:QQdiamond} lies in the $xz$ plane at the angle $\theta=\chg{-2\tan^{-1}[\tan(\varphi/4)\tan(k/2)]}$, which winds once and monotonically for $0<\varphi<2\pi$, with $\theta_k'=-\sin(\varphi/2)/[1+\cos(\varphi/2)\cos k]$. In terms of this angle,
\begin{equation}
q^2(\theta)=\frac{4t^2\sin^2(\varphi/2)}{1-\cos(\varphi/2)\cos\theta},
\label{eq:qtheta}
\end{equation}
which we use to evaluate Eq.~\eqref{eq:Tcavg}. Since the flat band is empty for every $\mu<0$, $r_{\mathrm{FD}}\to1$ as $T\to0$ at all $k$, and $\mu^*=0$: the electron and hole domes touch at $\mu=0$ [see Fig.~\ref{fig:fddomes}(b)]. For $|\mu|\ll q_{\min}=2t[1-|\cos(\varphi/2)|]^{1/2}$, the first form of Eq.~\eqref{eq:rlowT} becomes independent of $k$, $r_{\mathrm{FD}}\simeq(1-2\eta)/(1+2\eta)$ with $\eta=n_F(-\mu)$. The condition $r=\sqrt3/2$ gives $\eta=(2-\sqrt3)^2/2$, i.e., $e^{\beta|\mu|}=13+8\sqrt3$, and
\begin{equation}
T_c^{\mathrm{FD}}\simeq\frac{|\mu|}{\ln(13+8\sqrt3)}=0.30390\,|\mu|
\label{eq:Tcsmall}
\end{equation}
at every flux. At the caging point, $q_k=2t$, $r_{\mathrm{FD}}$ does not depend on $k$, and the condition $\zeta_-/\zeta_+=(2-\sqrt3)^2$ gives $T_c^{\mathrm{FD}}(\mu)$ as the solution of
\begin{equation}
\frac{2e^{\beta\mu}(\cosh2\beta t+\cosh\beta\mu)}{(1+e^{\beta\mu})(\cosh2\beta t+e^{\beta\mu})}=(2-\sqrt3)^2.
\label{eq:Tccaging}
\end{equation}
For $\mu\to-\infty$, it reduces to $\cosh(2t/T_c^P)=(2+\sqrt3)^2$, i.e., Eq.~\eqref{eq:TcFlat} with $\Omega=2t$, and for $|\mu|\ll2t$ to Eq.~\eqref{eq:Tcsmall}. 
At $\mu=-5t$, already $T_c^{\mathrm{FD}}\geq0.998\,T_c^P$ at all fluxes.

\subsection{Child and residual sectors}
\label{sec:fdchild}

The phases of $\rho^{\mathrm{FD}}$ and $\rho_R^{\mathrm{FD}}$ are not quantized, and we compute them with the discrete parallel transport described in the SM~\cite{SM} (Fig.~\ref{fig:fdmaps}). They reduce to the phases of $\rho$ and $\rho_R$ for $\mu\to-\infty$: for the square-root SSH chain at $t_1/t_2=0.6$, $\mu=-10\,t_2$, and $T=0.3\,t_2$, they equal $1.5180$ and $0.3559$, as for $\rho$ and $\rho_R$. For $\mu$ in the lowest gap and $T\to0$, the lowest child band is filled and all others are empty, so $\rho^{\mathrm{FD}}$ and $\rho_R^{\mathrm{FD}}$ tend to the same pure states as $\rho$ and $\rho_R$, and Eq.~\eqref{eq:T0} holds. At $\mu=-1.2\,t_2$ and $T=0.003\,t_2$, the child and residual phases of the square-root SSH chain are $1.8359$ and $0.5303$, and the child phase of the diamond chain at $\Phi=\Phi_0/4$, $\mu=-0.5\,t$, and $T=0.003\,t$ is $-\pi/2$. At $\mu=0$, the residual sector is maximally mixed, and its phase vanishes. On the grids of Fig.~\ref{fig:fdmaps}, the moduli of the Uhlmann amplitudes stay above $0.26$~\cite{SM}, so these phases vary continuously: between $-0.218$ and $1.836$ for the child and between $0$ and $0.530$ for the residual state of the square-root SSH chain, and between $-\pi/2$ and $0.752$ for the child state of the diamond chain. The residual sector of the diamond chain is one dimensional, and its phase vanishes identically.

\section{Discussion and conclusions}
\label{sec:conclusions}

We have shown that the topology that square-root and $2^n$-root insulators inherit from their parents can be diagnosed at finite temperature by the Uhlmann phase of the parent sector of the child Gibbs state. The central result is Eq.~\eqref{eq:rhoPR}: the parent-sector state is a function of the parent Hamiltonian, with the parent's eigenvectors and weights $\cosh(\beta\varepsilon_n)$ set by the square-root energies. For \chg{1D} chiral parents, its Uhlmann phase is therefore quantized and undergoes a thermal transition,
with a closed form
in the flat-band limit. The full child state and the residual sector have nonquantized phases, which we traced to the nonquantized Berry phase of the residual bands.
The fourth-root SSH chain and the fourth-root Creutz ladder show that the parent-sector phase stays quantized after a second square root, with critical temperatures lowered by the recursive weights,
while the zero-temperature averaging rule
applies at each root level. In \chg{2D}, both the parent and residual sectors carry quantized Uhlmann numbers equal at low temperature to the Chern number of the upper parent band, and the same holds at the fourth-root level. Their critical temperatures depend on the choice of unit cell, as for the parent's own Gibbs state, but only the parent-sector state is independent of how the decorating sites are embedded. Finally, 
we established an exact analytical relation between the Gibbs states of the child and squared models through a matrix raised to a matrix power. The chemical potentials it requires are pinned to the energies of the square-root edge states.

\chg{For noninteracting fermions at chemical potential $\mu$ (Sec.~\ref{sec:fermions}), restricting the many-body state to the parent sites is a genuine partial trace. The reduced state, normalized by the mean number of fermions in the parent sector, is again a rescaled parent, Eqs.~\eqref{eq:CPR} and \eqref{eq:rhoPFD}, with weights $\zeta(\varepsilon_n)$ set by the square-root energies and the Fermi function, so that its Uhlmann phase remains quantized. Pauli blocking lowers the critical temperature below $T_c^P$, which is recovered in the dilute limit. With holes as the carriers for $\mu>0$, the phase is $\pi$ inside an electron and a hole dome. These domes are separated by a trivial window around $\mu=0$ in the square-root SSH chain and touch at $\mu=0$ in the diamond chain, where $T_c^{\mathrm{FD}}\simeq|\mu|/\ln(13+8\sqrt3)$ at small $|\mu|$. The child and residual sectors remain nonquantized.}

From an experimental perspective, topological Uhlmann phases have been measured by purifying the thermal state with an ancilla and interfering the transported amplitudes~\cite{Viyuela2018,Mastandrea2025}. The parent-sector state requires one additional step, a postselection on the parent sublattice, which succeeds with probability $w_P$ (one half for the square-root SSH chain). Alternatively, since $\rho_P$ is an explicit function of the parent Hamiltonian, it can be prepared directly as a state of the parent lattice. \chg{For fermions at finite filling (Sec.~\ref{sec:fermions}), no postselection is needed: the reduced state of the parent modes is fixed by the correlations $\langle c_i^\dagger c_j\rangle$ between parent sites alone.} Sublattice-resolved control is natural in the photonic, acoustic, and electrical-circuit platforms where square-root topology has been realized~\cite{Kremer2020,Yan2020,Song2020,Kang2023,Guo2023}.

Several extensions suggest themselves. The block structure of Eq.~\eqref{eq:expH} holds for any function of a chiral square-root Hamiltonian. It therefore applies to other mixed-state probes, such as the interferometric and ensemble geometric phases~\cite{Sjoqvist2000,Bardyn2018}, and to dissipative steady states that are functions of $H$\chg{, e.g., energy-diagonal steady states whose weights depend only on the child energies}. Pseudo-Hermitian $n$-root models~\cite{Marques2022,Viedma2024,Marques2026} are another natural target, provided that thermal states are defined through the appropriate metric~\cite{Jakubsky2007,Gardas2016}. It would also be interesting to relate the parent-sector Uhlmann phase to recent finite-temperature topological indicators~\cite{Hannukainen2026} and to the geometry of reduced and degenerate mixed states~\cite{Wang2025b,Vasani2026,Hou2026}.

\begin{acknowledgments}
The author acknowledges useful discussions with Ricardo Dias and Guilherme Moreira.
The author acknowledges funding by national funds through FCT - Funda\c{c}\~{a}o para a Ci\^{e}ncia e a Tecnologia, I.P., under the project UID/50025/2025 (doi.org/10.54499/UID/50025/2025), UID/PRR/50025/2025 (doi.org/10.54499/UID/PRR/ 50025/2025), UID/PRR2/50025/2025 (doi.org/10.54499/UID/PRR2/50025/2025) and the Associate Laboratory i3N - LA/P/0037/2020 (doi.org/10.54499/LA/P/0037/2020), including financial support through the work Contract No.~CDL-CTTRI-91-SGRH/2024.
\end{acknowledgments}

\section*{AI Use Disclosure}

The AI models Claude Opus 5.5 and Claude Opus 5.6 (Anthropic) were used throughout this work. The author supplied the research question, extensive notes on the Uhlmann phase of two-band models and on the relation between the Gibbs states of child and parent, and a Mathematica notebook. Under the author's direction, Claude drafted and revised the main text and the Supplemental Material, derived and checked equations, corrected and extended the notebook, wrote the Python and TikZ code that produces the numerical results and the figures, and compiled and checked the references. Claude also identified the unit-cell dependence of the critical temperatures (Sec.~\ref{sec:haldane}) and the mirror symmetry that quantizes the Uhlmann phase of the outer residual sector of the fourth-root Creutz ladder (Sec.~\ref{sec:fourth}), and worked out the extension to noninteracting fermions (Sec.~\ref{sec:fermions}) from a question posed by the author. The author selected the models, examined the main derivations step by step, modified and checked the list of references, edited the text, and requested corrections. The author takes full responsibility for the content of this paper.

%


\onecolumngrid
\clearpage
\par 
\makeatletter
\fussy
\emergencystretch=8pt
\let\set@listindent\set@listindent@parshape
\def\title@column#1{\minipagefootnote@init #1\minipagefootnote@foot}
\ifdefined\frontmatter@init
  \frontmatter@init
  \let\author\frontmatter@author
  \let\affiliation\S@affiliation
  \def\maketitle{%
    \let\S@label\label
    \let\label\@gobble 
    \frontmatter@maketitle
    \let\label\S@label}
\else 
  \def\title#1{\begin{center}\textbf{#1}\end{center}}
  \def\author#1{\begin{center}#1\end{center}}
  \def\affiliation#1{\begin{center}\textit{#1}\end{center}}
  \let\maketitle\relax
\fi
\let\addtocontents\S@addtocontents
\renewcommand{\theequation}{S\arabic{equation}}
\renewcommand{\thefigure}{S\arabic{figure}}
\renewcommand{\thetable}{S\arabic{table}}
\renewcommand{\thesection}{S\arabic{section}}
\renewcommand{\thesubsection}{\thesection.\arabic{subsection}}
\renewcommand{\p@subsection}{}
\setcounter{equation}{0}
\setcounter{figure}{0}
\setcounter{table}{0}
\setcounter{section}{0}
\setcounter{page}{1}
\def\theHequation{S\arabic{equation}}
\def\theHfigure{S\arabic{figure}}
\def\theHtable{S\arabic{table}}
\hypersetup{pageanchor=false}
\makeatother

\title{Supplemental Material for ``Thermal topology of square-root and $2^n$-root topological insulators''}

\author{A. M. Marques}
\affiliation{Department of Physics $\&$ i3N, University of Aveiro, 3810-193 Aveiro, Portugal}

\maketitle

Equations, figures, and sections of the main text are referred to without the prefix S. Throughout, $k_B=1$ and $\beta=1/T$.

\tableofcontents

\section{Uhlmann holonomy and its numerical evaluation}
\label{sec:S-uhlmann}

\subsection{Connection}

Let $\rho_k$ be a full-rank density matrix depending smoothly on $k$, and let $w_k=\sqrt{\rho_k}\,V_k$ be an amplitude, with $V_k$ unitary. Uhlmann's parallel-transport condition~\cite{S-Uhlmann1986,S-Uhlmann1991} requires $w_k^\dagger\partial_kw_k$ to be Hermitian. Inserting $w_k=\sqrt{\rho}\,V$ and multiplying by $V$ from the left and $V^\dagger$ from the right, the condition becomes
\begin{equation}
\rho X+X\rho=[\partial_k\sqrt\rho,\sqrt\rho],\qquad X\equiv(\partial_kV)V^\dagger=-X^\dagger.
\label{eq:S-sylvester}
\end{equation}
In the eigenbasis $\rho=\sum_ip_i\ket{u_i}\bra{u_i}$, the solution of this Sylvester equation is $X_{ij}=\braket{u_i|[\partial_k\sqrt\rho,\sqrt\rho]|u_j}/(p_i+p_j)$. Using $\braket{u_i|\partial_k\sqrt\rho|u_j}=(\sqrt{p_j}-\sqrt{p_i})\braket{u_i|\partial_ku_j}$ for $i\neq j$, which follows from $\braket{\partial_ku_i|u_j}=-\braket{u_i|\partial_ku_j}$, one finds
\begin{equation}
\braket{u_i|[\partial_k\sqrt\rho,\sqrt\rho]|u_j}=(\sqrt{p_i}-\sqrt{p_j})^2\braket{u_i|\partial_ku_j},
\end{equation}
which vanishes for $i=j$. Hence $X=A_\U$ with $A_\U$ given by Eq.~\Meqref{eq:AU} of the main text. The transport equation $\partial_kV=A_\U V$ is solved by $V(k)=\Pop\exp[\int_{k_0}^kA_\U\,\dd k']\,V(k_0)$, with later momenta to the left. The Uhlmann phase is the argument of the overlap between the initial and final amplitudes,
\begin{equation}
\Phi_\U=\arg\Tr\big[w_{k_0}^\dagger w_{k_0+2\pi}\big]=\arg\Tr\big[\rho_{k_0}V(k_0+2\pi)V(k_0)^\dagger\big]=\arg\Tr\Big[\rho_{k_0}\Pop e^{\oint A_\U\,\dd k}\Big].
\label{eq:S-phiU}
\end{equation}
For Gibbs weights $p_i\propto e^{-\beta E_i}$, the coefficient in Eq.~\Meqref{eq:AU} is $(\sqrt{p_i}-\sqrt{p_j})^2/(p_i+p_j)=1-2/(\sqrt{p_i/p_j}+\sqrt{p_j/p_i})=1-\sech[\beta(E_i-E_j)/2]$.

\subsection{Two-band states}

For $\rho=\frac12(1+r\hat{\mathbf n}\cdot\bsig)$, the eigenvalues are $p_\pm=(1\pm r)/2$ and the projectors are $P_\pm=\frac12(1\pm\hat{\mathbf n}\cdot\bsig)$. The coefficient in Eq.~\Meqref{eq:AU} is $1-2\sqrt{p_+p_-}=1-\sqrt{1-r^2}$, and $A_\U=(1-\sqrt{1-r^2})(P_+\partial_kP_-+P_-\partial_kP_+)$. Since $\partial_kP_\pm=\pm\frac12\partial_k\hat{\mathbf n}\cdot\bsig$,
\begin{equation}
P_+\partial_kP_-+P_-\partial_kP_+=-\tfrac12(\hat{\mathbf n}\cdot\bsig)(\partial_k\hat{\mathbf n}\cdot\bsig)=-\tfrac{i}{2}(\hat{\mathbf n}\times\partial_k\hat{\mathbf n})\cdot\bsig,
\label{suppeq:s4}
\end{equation}
where $\hat{\mathbf n}\cdot\partial_k\hat{\mathbf n}=0$ was used. This proves Eq.~\Meqref{eq:AU2}. For $\hat{\mathbf n}=(\cos\theta_k,\sin\theta_k,0)$, $A_\U=-\frac{i}{2}(1-\sqrt{1-r^2})\theta_k'\sigma_z$, so $\Pop e^{\oint A_\U dk}=e^{-i\alpha\sigma_z}$ with $\alpha=\frac12\oint(1-\sqrt{1-r^2})\theta_k'\,\dd k$. Then $\Tr[\rho_{k_0}e^{-i\alpha\sigma_z}]=\cos\alpha$, because $\Tr[(\hat{\mathbf n}\cdot\bsig)\sigma_z]=0$ for a planar $\hat{\mathbf n}$. With $\alpha=\gamma-\frac12\oint\sqrt{1-r^2}\,\theta_k'\,\dd k$ and $\sin\gamma=0$, Eq.~\Meqref{eq:PhiU2} follows. In the topological phase, $\theta_k$ winds by $\pm2\pi$. If $r(k,T)$ decreases monotonically with $T$ at every $k$, which is the case for $r=\tanh(\beta E_k)$ and for $r_P$ of Eqs.~\Meqref{eq:rP} and \Meqref{eq:rPchiral}, the integral grows monotonically from $0$ to $\pi$, and the amplitude $\cos\alpha$ crosses zero exactly once, at $T_c$.

\textit{Flat-band critical temperatures.} If $r$ is independent of $k$, the integral factorizes as $\sqrt{1-r^2}\,\gamma$, and Eq.~\Meqref{eq:Tc} with $\gamma=\pi$ gives $\sqrt{1-r^2}=1/2$, i.e., $r=\sqrt3/2$. For the Gibbs state of a flat chiral band, $r=\tanh(\Delta/T)$, which gives $T_c^G=\chg{\Delta/\tanh^{-1}(\sqrt3/2)}=\Delta/\ln(2+\sqrt3)$~\cite{S-Viyuela2014}. For the parent-sector state of a child with flat bands at $0$ and $\pm\Omega$, $g_-=\cosh0=1$ and $g_+=\cosh(\beta\Omega)$, so $r_P=(\cosh\beta\Omega-1)/(\cosh\beta\Omega+1)=\tanh^2(\beta\Omega/2)$. Then $\tanh(\Omega/2T_c^P)=(3/4)^{1/4}$, which is Eq.~\Meqref{eq:TcFlat}. Numerically, $\chg{2\tanh^{-1}[(3/4)^{1/4}]}=3.32577$, so $T_c^P=0.300682\,\Omega$. The fourth-root analog, Eq.~\Meqref{eq:TcFlat4}, is derived in Sec.~\ref{sec:S-fourth}.

\subsection{Discrete parallel transport}

We discretize the loop as $k_j=k_0+2\pi j/N$, $j=0,\dots,N$, with $\rho_N=\rho_0$. The discrete transport chooses $w_{j+1}$ such that $w_j^\dagger w_{j+1}$ is positive definite, which maximizes the fidelity $\mathrm{Re}\Tr(w_j^\dagger w_{j+1})$. Writing $M_j=\sqrt{\rho_j}\sqrt{\rho_{j+1}}=U_j|M_j|$ (polar decomposition, $|M_j|=\sqrt{M_j^\dagger M_j}$) and $w_j=\sqrt{\rho_j}V_j$, the choice $V_{j+1}=U_j^\dagger V_j$ gives $w_j^\dagger w_{j+1}=V_j^\dagger U_j|M_j|U_j^\dagger V_j>0$. Therefore
\begin{equation}
\Phi_\U^{(N)}=\arg\Tr\Big[\rho_0\,U_{N-1}^\dagger\cdots U_1^\dagger U_0^\dagger\Big].
\label{eq:S-discrete}
\end{equation}
Each factor depends only on $\rho_j$ and $\rho_{j+1}$, so Eq.~\eqref{eq:S-discrete} is gauge invariant and does not require eigenvectors that are smooth in $k$. Expanding $U_j^\dagger=1+A_\U(k_j)\,\delta k+O(\delta k^2)$ shows that the product converges to $\Pop e^{\oint A_\U dk}$ as $N\to\infty$. In practice, we work in the eigenbasis $W_j$ of $\rho_j$ (columns are eigenvectors). With $O_j=W_j^\dagger W_{j+1}$, we compute the singular-value decomposition $\tilde M_j=\mathrm{diag}(\sqrt{p_j})\,O_j\,\mathrm{diag}(\sqrt{p_{j+1}})=a_js_jb_j^\dagger$, and the product of the matrices $b_ja_j^\dagger$ telescopes to $W_0^\dagger(\prod_jU_j^\dagger)W_0$ because $W_N=W_0$. The cost is $O(Nd^3)$ for $d$ bands, and all temperatures are treated in a single batched loop. Degenerate eigenvalues, such as the zero modes of the two-dimensional residual sectors, do not cause any difficulty because only $\rho_j$ enters.

\subsection{Uhlmann numbers}

In two dimensions, we take $N_x$ values $k_x=2\pi(i+\frac12)/N_x$ and, for each of them, compute the Uhlmann amplitude $\mathcal A(k_x)=\Tr[\rho_{(k_x,0)}V(k_x)]$ along the loop of $N_y$ values of $k_y$, starting at $k_y=0$. The Uhlmann number is the winding of $\mathcal A(k_x)$, $n_\U=\frac{1}{2\pi}\sum_i\arg[\mathcal A(k_{x,i+1})/\mathcal A(k_{x,i})]$, which is an integer by construction. We use $N_x\times N_y=24\times36$. For a $48\times72$ grid at $\phi=\pi/4$ and $\pi/2$, the critical temperatures of all sectors change by at most one step of the temperature grid. The temperature grids are $T\in[0.005,1]$ (120 points) for the square-root model, $T\in[0.01,3]$ (120 points) for the Haldane parent, and $T\in[0.001,0.12]$ (120 points) for the fourth-root model. The flux grid has 96 points, $\phi=2\pi(i+\frac12)/96$, and we used $n_\U(2\pi-\phi)=-n_\U(\phi)$ for the fourth-root model. The Uhlmann number can change only where $\mathcal A(k_x)$ vanishes for some $k_x$. Figure~\ref{fig:S-amp2d} shows $|\mathcal A(k_x)|$ at $\phi=\pi/2$ on a finer grid of $96$ values of $k_x$.

\section{Thermal states of square-root Hamiltonians}
\label{sec:S-block}

\subsection{Block structure}

For $H$ of Eq.~\Meqref{eq:Hsqrt}, $H^{2m}=(Q^\dagger Q)^m\oplus(QQ^\dagger)^m$ and
\begin{equation}
H^{2m+1}=\begin{pmatrix}0&(Q^\dagger Q)^mQ^\dagger\\Q(Q^\dagger Q)^m&0\end{pmatrix}.
\end{equation}
Summing the exponential series separately over even and odd powers gives Eq.~\Meqref{eq:expH}. The even part is $\cosh(\beta\sqrt{Q^\dagger Q})\oplus\cosh(\beta\sqrt{QQ^\dagger})$, and the off-diagonal blocks of the odd part are $-S\,Q^\dagger$ and $-Q\,S$, with $S=\sum_m\beta^{2m+1}(Q^\dagger Q)^m/(2m+1)!=\sinh(\beta\sqrt{Q^\dagger Q})/\sqrt{Q^\dagger Q}$. Since $\cosh\sqrt x$ and $\sinh(\sqrt x)/\sqrt x$ are entire functions of $x$, these expressions are well defined even when $Q^\dagger Q$ is singular. The same decomposition applies to any function $F(H)=F_e(H)+F_o(H)$: the even part $F_e(H)=F_e(\sqrt{H^2})$ is block diagonal and the odd part is block off-diagonal.

\subsection{Spectral relations and sector weights}

If $Q^\dagger Q\ket{p}=\lambda\ket{p}$ with $\lambda>0$, then $QQ^\dagger(Q\ket p)=\lambda Q\ket p$ and $\|Q\ket p\|^2=\lambda$, so $\ket r=Q\ket p/\sqrt\lambda$ is a normalized eigenvector of $QQ^\dagger$ with the same eigenvalue. Conversely, $Q^\dagger\ket r=\sqrt\lambda\ket p$. Hence $H(\ket p\pm\ket r)/\sqrt2=\pm\sqrt\lambda(\ket p\pm\ket r)/\sqrt2$. The kernels of $Q$ and $Q^\dagger$ contribute zero modes of $H$ that lie entirely in one sector, and their numbers $n_0^P$ and $n_0^R$ satisfy $n_0^R-n_0^P=d_R-d_P$. Therefore $Z_R-Z_P=n_0^R-n_0^P=d_R-d_P$, since each zero mode contributes $\cosh0=1$. For the square-root SSH chain, $d_P=d_R=2$, so $Z_P=Z_R$ and $w_P=1/2$ at all $k$. Zero modes occur only at $k=0$, where the parent eigenvalue $c-E_0=0$ gives one zero mode in each sector. For the diamond chain, $d_P=2$, $d_R=1$, $Q^\dagger Q$ has the eigenvalues $0$ and $q_k^2$, and $w_P(k)=(1+\cosh\beta q_k)/(1+2\cosh\beta q_k)$. For the square-root Haldane model, $d_P=2$, $d_R=9$, and the seven zero modes of $QQ^\dagger$ give $Z_R=Z_P+7$.

\subsection{Parent-sector state and parent Gibbs state}

Both $\rho_P$ and $\rho_P^G=e^{-\beta H_P}/Z_P^G$ are functions of $H_P$. From $Z_P^G\rho_P^G=e^{-\beta H_P}$ one obtains $H_P=-T\ln(Z_P^G\rho_P^G)$, and from $Z_P\rho_P=\cosh(\beta\sqrt{c+H_P})$, with all eigenvalues $\geq1$, one obtains $H_P=\chg{T^2[\cosh^{-1}(Z_P\rho_P)]^2}-c$. Substituting each expression into the other state gives Eq.~\Meqref{eq:rhoPrhoG}. The normalization constants are functions of the spectrum only.

\section{\texorpdfstring{$2^n$}{2n}-root recursion}
\label{sec:S-2n}

\textit{Lemma.} Let $H_m=\left(\begin{smallmatrix}0&Q_m^\dagger\\Q_m&0\end{smallmatrix}\right)$ act on $\mathcal S_{m-1}\oplus\mathcal R_m$ with $Q_m^\dagger Q_m=c_m+H_{m-1}\geq0$. Then, for any function $F$,
\begin{equation}
\Pi_{\mathcal S_{m-1}}F(H_m)\Pi_{\mathcal S_{m-1}}=F_e\big(\sqrt{c_m+H_{m-1}}\big),\qquad
\Pi_{\mathcal R_m}F(H_m)\Pi_{\mathcal R_m}=F_e\big(\sqrt{Q_mQ_m^\dagger}\big),
\label{eq:S-lemma}
\end{equation}
where $F_e(x)=[F(x)+F(-x)]/2$. \textit{Proof.} The odd part of $F$ has vanishing diagonal blocks, and the even part is a function of $H_m^2=(c_m+H_{m-1})\oplus Q_mQ_m^\dagger$.

\textit{Recursion.} Start from $F_n(x)=e^{-\beta x}$, whose even part is $\cosh(\beta x)$. The lemma at level $n$ gives the $\mathcal S_{n-1}$ block $G_{n-1}(H_{n-1})$ with $G_{n-1}(\lambda)=\cosh(\beta\sqrt{c_n+\lambda})$. Applying the lemma at level $n-1$ with $F=G_{n-1}$ gives $G_{n-2}(H_{n-2})$ with $G_{n-2}(\lambda)=\frac12[G_{n-1}(\sqrt{c_{n-1}+\lambda})+G_{n-1}(-\sqrt{c_{n-1}+\lambda})]$, and so on down to $\mathcal S_0=\mathcal H_P$. The result is
\begin{equation}
\Pi_Pe^{-\beta H_n}\Pi_P=\frac{1}{2^{n-1}}\sum_{\sigma_1,\dots,\sigma_{n-1}=\pm}\cosh\Big(\beta\sqrt{c_n+\sigma_{n-1}\sqrt{c_{n-1}+\cdots+\sigma_1\sqrt{c_1+H_P}}}\Big),
\label{eq:S-recursion}
\end{equation}
which is Eq.~\Meqref{eq:rhoPn} of the main text. All radicands are nonnegative, because $c_m+\lambda\geq0$ for every eigenvalue $\lambda$ of $H_{m-1}$, including the negative ones, since $Q_m^\dagger Q_m\geq0$. The arguments $\sqrt{c_n+\sigma_{n-1}\sqrt{\cdots}}$ are the positive energies of $H_n$ that descend from the parent eigenvalues.

\textit{Fourth root.} For $n=2$, with the inner square-root Hamiltonian $H_1$ (sectors $P$ and $R_2$) and the outer block $G$ ($G^\dagger G=c_2+H_1$, sector $R_4$), the three diagonal blocks of $e^{-\beta H_2}$ are
\begin{align}
\Pi_Pe^{-\beta H_2}\Pi_P&=\tfrac12\Big[\cosh\big(\beta\sqrt{c_2+\sqrt{c_1+H_P}}\big)+\cosh\big(\beta\sqrt{c_2-\sqrt{c_1+H_P}}\big)\Big],\\
\Pi_{R_2}e^{-\beta H_2}\Pi_{R_2}&=\tfrac12\Big[\cosh\big(\beta\sqrt{c_2+\sqrt{c_1+H_{R_2}}}\big)+\cosh\big(\beta\sqrt{c_2-\sqrt{c_1+H_{R_2}}}\big)\Big],\\
\Pi_{R_4}e^{-\beta H_2}\Pi_{R_4}&=\cosh\big(\beta\sqrt{GG^\dagger}\big)=\cosh\big(\beta\sqrt{c_2+H_{R_4}}\big),
\end{align}
where $c_1+H_{R_2}=QQ^\dagger$. The second line follows from the lemma applied to the $\mathcal R_2$ block of $H_1$, and it gives the weight $\cosh(\beta\sqrt{c_2})$ to the zero modes of $QQ^\dagger$. These are the expressions used for Figs.~\Mref{fig:fourth} and \Mref{fig:haldane}(f)--\Mref{fig:haldane}(h) of the main text.

\section{Zero-temperature limits}
\label{sec:S-T0}

As $T\to0$, the weights $\cosh(\beta\varepsilon_n)$ of $\rho_P$ and $\rho_R$ are dominated by the largest $\varepsilon_n$, and the child Gibbs weights $e^{-\beta E}$ by the lowest child band $-\varepsilon_{\max}$. All three states become pure, and their Uhlmann phases become Berry phases~\cite{S-Viyuela2014}. The lowest child band is $\ket{\psi}=(\ket{p}-\ket{r})/\sqrt2$, with $\ket r=Q\ket p/\sqrt{c+E}$. If $\ket p$ is smooth and periodic in $k$, so is $\ket r$, and since $\ket p$ and $\ket r$ live in orthogonal sectors,
\begin{equation}
i\braket{\psi|\partial_k\psi}=\tfrac12\big(i\braket{p|\partial_kp}+i\braket{r|\partial_kr}\big).
\end{equation}
Integrating over the BZ gives $\gamma_\psi=\frac12(\gamma_P^{\max}+\gamma_R^{\max})$ in this gauge. A change of gauge shifts $\gamma_P^{\max}$ and $\gamma_R^{\max}$ by the same multiple of $2\pi$, so Eq.~\Meqref{eq:T0} holds modulo $\pi$. Numerically, for the square-root SSH chain at $T=0.01\,t_2$: for $t_1/t_2=0.3$, $\Phi_\U=1.640$, $\Phi_\U^P=\pi$, and $\Phi_\U^R=0.138$; for $t_1/t_2=0.6$, $1.836$, $\pi$, and $0.530$; for $t_1/t_2=1.4$, $-0.371$, $0$, and $-0.742$. These values satisfy Eq.~\Meqref{eq:T0} to within $10^{-5}$.

For the diamond chain, the residual sector is one dimensional, so $\ket r=e^{i\chi_k}$ is a phase with $\chi_{k+2\pi}=\chi_k+2\pi m$. Its Berry phase is a multiple of $2\pi$, and Eq.~\Meqref{eq:T0} gives $\Phi_\U(T\to0)=\gamma_P/2=\pi/2$ (mod $\pi$). The direct evaluation of the Zak phases of the diamond chain gives $-\pi/2$ for both dispersive bands and $\pi$ for the flat band at every flux $0<\Phi<\Phi_0$. \chg{Exchanging B and C maps $H(k;\Phi)$ of Eq.~\Meqref{eq:Hdiamond} onto $H(k;-\Phi)$. Since this is a $k$-independent unitary, it leaves every Uhlmann amplitude unchanged, so these values do not depend on the orientation of the flux.
	They do depend on the unit cell. Grouping $\mathrm A_n$ with $\mathrm B_{n-1}$ and $\mathrm C_{n-1}$ replaces $a_k$ and $b_k$ by $e^{-ik}a_k$ and $e^{-ik}b_k$, i.e., $H(k;\Phi)$ by $H(-k;-\Phi)$. With $k_0=0$, the reversal of $k$ conjugates every Uhlmann amplitude, and the reversal of the flux leaves it unchanged. The child phase then changes sign at all temperatures, the dispersive bands have the Zak phase $+\pi/2$, and the flat band, which has no weight on A, keeps $\pi$. The same holds for the fourth-root Creutz ladder of Sec.~\ref{sec:S-fourth}, whose child phase then tends to $+3\pi/4$.}

At the fourth-root level, the same argument applies to $H_2$, with $H_1$ in the role of the parent. The lowest band of $H_2$ is $(\ket{\psi_1}-\ket{r_4})/\sqrt2$, where $\ket{\psi_1}$ is the highest band of $H_1$, with energy $\varepsilon_{\max}$, and $\ket{r_4}=G\ket{\psi_1}/\sqrt{c_2+\varepsilon_{\max}}$ is the highest band of $GG^\dagger$. Its Berry phase is therefore $\frac12(\gamma_{\psi_1}+\gamma_{R_4}^{\max})$ (mod $\pi$). The highest and lowest bands of $H_1$, $(\ket p\pm\ket r)/\sqrt2$, differ only by the sign of $\ket r$ and have the same Berry phase, which is the zero-temperature phase $\Phi_\U^{(2)}(T\to0)$ of the square-root child. This gives Eq.~\Meqref{eq:T04}, which we check numerically in Sec.~\ref{sec:S-fourth}.

In two dimensions, the map $\ket p\mapsto\ket r=Q\ket p/\sqrt{c+E}$ is a smooth isomorphism between the Bloch line bundles of the parent and residual bands, whenever $c+E>0$ throughout the BZ. The same holds for $\ket p\mapsto(\ket p\pm\ket r)/\sqrt2$. Isomorphic bundles have equal Chern numbers. Hence the highest residual band and the lowest child band have the Chern number $\chg{\mathcal C_P^{\max}}$ of the highest parent band. For the two-band Haldane parent, $\chg{\mathcal C_P^{\max}}=-\chg{\mathcal C_P^{\min}}$. At the fourth-root level, the argument applies twice.

\section{Matrix raised to a matrix power}
\label{sec:S-matpow}

\subsection{Definition and inversion}

For a positive-definite matrix $A$ and a square matrix $B$, two matrix powers can be defined, $e^{(\ln A)B}$ and $e^{B\ln A}$~\cite{S-Barradas1994,S-Cardoso2018}, where $\ln A$ is the principal logarithm~\cite{S-Higham2008}. They coincide when $[A,B]=0$, and we then write $A^B$.

\textit{Theorem.} Let $A>0$ and $B$ be Hermitian with $[A,B]=0$, and let $C=A^B$. Then $C>0$ and $[C,B]=0$. If, in addition, $B$ is invertible, then
\begin{equation}
A=C^{B^{-1}}.
\label{eq:S-inv}
\end{equation}
\textit{Proof.} Commuting Hermitian matrices have a common eigenbasis, in which $A=\mathrm{diag}(a_i)$ with $a_i>0$ and $B=\mathrm{diag}(b_i)$ with $b_i\in\mathbb R$. Then $B\ln A=\mathrm{diag}(b_i\ln a_i)$ is Hermitian, and $C=\mathrm{diag}(c_i)$ with $c_i=a_i^{b_i}>0$. Hence $C>0$ and $C$ commutes with $B$. The principal logarithm inverts the exponential on Hermitian matrices, so $\ln C=B\ln A$. If $b_i\neq0$ for all $i$, then $B^{-1}\ln C=\ln A$, i.e., $a_i=c_i^{1/b_i}=\exp(\ln c_i/b_i)$, and exponentiation gives Eq.~\eqref{eq:S-inv}. $\square$

If $B$ is singular, every eigenvalue $a_i$ with $b_i=0$ is mapped to $c_i=1$, and the map $A\mapsto A^B$ is not injective. For a Hamiltonian exponent, the inversion therefore requires the absence of zero-energy states. If $[A,B]\neq0$, the two powers differ and $(A^B)^{B^{-1}}\neq A$ in general~\cite{S-Barradas1994,S-Cardoso2018}.

\subsection{Gibbs states}

Let $\rho_\mu=e^{-\beta(H-\mu)}/Z_\mu$. For any $\mu$ and $\nu$, $(Z_\mu\rho_\mu)^{H-\nu}=e^{-\beta(H-\nu)(H-\mu)}$. The choice $\mu=-\nu=\pm\sqrt c$ is the unique one for which $(H-\mu)(H-\nu)=H^2-c$, and it gives Eq.~\Meqref{eq:rhosq}. Equation~\Meqref{eq:rhoinv} follows from the theorem. The exponent $H_\pm=H\mp\sqrt c$ is singular exactly when $\pm\sqrt c$ is an eigenvalue of $H$. Since the eigenvalues of $H$ are $\pm\sqrt{c+E_n}$ and zero, this happens only if $E_n=0$, i.e., if the parent has a zero-energy state. For the square-root SSH chain this occurs only at $t_1=t_2$, $k=\pi$.

\textit{Fourth root.} For $H_2$ with $H_2^2=(c_2+H_1)\oplus(c_2+H_{R_4})$ and $H_1^2=(c_1+H_P)\oplus(c_1+H_{R_2})$, one has
\begin{equation}
\prod_{j=1}^{4}(H_2-\mu_j)=(H_2^2-c_2)^2-c_1=H_P\oplus H_{R_2}\oplus(H_{R_4}^2-c_1),\qquad \mu_j\in\big\{\pm\sqrt{c_2+\sqrt{c_1}},\pm\sqrt{c_2-\sqrt{c_1}}\big\},
\end{equation}
where the $\mu_j$ are the energies of the edge states of the fourth-root model, i.e., the images of the zero-energy edge states of the parent. Hence $e^{-\beta[(H_2^2-c_2)^2-c_1]}=(Z_1\rho_1)^{(H_2-\mu_2)(H_2-\mu_3)(H_2-\mu_4)}$, with $\rho_1=e^{-\beta(H_2-\mu_1)}/Z_1$. Its parent block is $e^{-\beta H_P}$. The exponent is invertible under the same condition as above, namely that the parent has no zero-energy state.

\section{Model details}
\label{sec:S-models}

\subsection{Square-root SSH chain}

The Bloch Hamiltonian is Eq.~\Meqref{eq:Hssh}, with the parent and residual blocks of Eqs.~\Meqref{eq:Hparentssh} and \Meqref{eq:HRssh}. The child bands are $\pm\sqrt{c\pm E_k}$, with $c=t_1^2+t_2^2$ and $E_k=(t_1^4+t_2^4+2t_1^2t_2^2\cos k)^{1/2}$. The bands $\pm\sqrt{c-E_k}$ touch zero energy at $k=0$, where $E_0=c$. This is why $H$ itself is singular and the shifted exponents $H_\pm$ are needed in Sec.~\Mref{sec:matrixpower}.

\subsection{Diamond chain}

With Eq.~\Meqref{eq:Hdiamond}, $Q=-t(a_k^*,b_k^*)$, $|a_k|^2=\chg{2+2\cos(k+\varphi/2)}$, $|b_k|^2=\chg{2+2\cos(k-\varphi/2)}$, and $a_kb_k^*=a_k^*b_k=2\cos k+2\cos(\varphi/2)$, which is real. Hence
\begin{equation}
Q^\dagger Q=t^2\begin{pmatrix}|a_k|^2&a_kb_k^*\\a_k^*b_k&|b_k|^2\end{pmatrix}=\frac{q_k^2}{2}\big(1+\hat{\mathbf d}_k\cdot\bsig\big),\qquad \mathbf d_k=2t^2\Big(\cos k+\cos\frac\varphi2,\,0,\,\chg{-\sin k\sin\frac\varphi2}\Big),
\end{equation}
with $|\mathbf d_k|=q_k^2/2$, as required for a rank-one matrix. The parent, $H_P=Q^\dagger Q-c$ with $c=2t^2$, is a Creutz ladder~\cite{S-Creutz1999} on the B and C sites, with leg hoppings $t^2e^{\pm i\varphi/2}$ (opposite phases on the two legs\chg{, such that a particle hopping anticlockwise around a square plaquette acquires the phase $\varphi$}), diagonal hoppings $t^2$, and rung hopping $2t^2\cos(\varphi/2)$. It has a flat band at $-c=-2t^2$ and a dispersive band $q_k^2-2t^2$. The residual block is $QQ^\dagger=q_k^2$, so the residual chain $H_R=q_k^2-2t^2$ has the on-site energy $2t^2$ and the hopping $2t^2\cos(\varphi/2)$. The parent-sector polarization is $r_P=\tanh^2(\beta q_k/2)$, and the Gibbs state of the parent ladder has $r=\tanh(\beta q_k^2/2)$. Both Bloch vectors lie in the $xz$ plane. At $\Phi=\Phi_0/2$, $q_k=2t$, and the critical temperatures are $T_c^P=2t/3.32577=0.6014\,t$ and $T_c^{\mathrm{par}}=2t^2/\ln(2+\sqrt3)=1.5187\,t^2$. The square root of the diamond chain, the fourth-root Creutz ladder, is described in Sec.~\ref{sec:S-fourth}.

\subsection{Square-root Haldane model}

We use reduced momenta $k_1,k_2\in[0,2\pi)$ along the two reciprocal-lattice directions, denoted $k_x$ and $k_y$ in the main text, and order the parent sublattices as $(\mathrm A,\mathrm B)$. Following the construction of Ref.~\cite{S-Marques2021c}, the $9\times2$ block $Q$ has the rows
\begin{equation}
Q=\begin{pmatrix}
\sqrt t&\sqrt t\\
0&\sqrt\lambda\big[e^{-i\phi/2}+e^{-i(k_2-k_1-\phi/2)}\big]\\
\sqrt\lambda\big[e^{i\phi/2}+e^{-i(\phi/2-k_2)}\big]&0\\
\sqrt t\,e^{ik_2}&\sqrt t\\
\sqrt\lambda\big[e^{-i\phi/2}+e^{i(\phi/2+k_1)}\big]&0\\
0&\sqrt\lambda\big[e^{i\phi/2}+e^{-i(\phi/2-k_1)}\big]\\
0&\sqrt\lambda\big[e^{i(\phi/2+k_1)}+e^{-i(\phi/2+k_2-k_1)}\big]\\
\sqrt\lambda\big[e^{-i(\phi/2-k_1)}+e^{i(\phi/2+k_2)}\big]&0\\
\sqrt t\,e^{ik_2}&\sqrt t\,e^{ik_1}
\end{pmatrix}.
\label{eq:S-Qhaldane}
\end{equation}
Rows 1, 4, and 9 are the sites on the three nearest-neighbor bonds, rows 3, 5, and 8 those on the next-nearest-neighbor A--A bonds, and rows 2, 6, and 7 those on the B--B bonds. Each next-nearest-neighbor site couples to its two neighbors with phases $e^{\pm i\phi/2}$, so the hopping through it is $\lambda e^{\pm i\phi}$. Then $Q^\dagger Q=c_1+H_P$ with $c_1=3t+6\lambda$, where $H_P$ is the Haldane Bloch Hamiltonian with nearest-neighbor hopping $t$, next-nearest-neighbor hopping $\lambda e^{\pm i\phi}$, and no sublattice mass.
The square-root Hamiltonian is $H_1=\left(\begin{smallmatrix}0&Q^\dagger\\Q&0\end{smallmatrix}\right)$ ($11\times11$), with seven zero-energy flat bands in the residual sector. We use $t=1$ and $\lambda=0.2/(3\sqrt3)\approx0.0385$, for which the parent gap at $\phi=\pi/2$ is $6\sqrt3\lambda=0.4$.

\subsection{Fourth-root Haldane model}

The fourth-root model is obtained by applying the square-root construction to the lattice of $H_1$~\cite{S-Marques2021c}. Each of the $18$ terms $\sqrt m\,e^{i\theta}$ ($m\in\{t,\lambda\}$) in the entries $Q_{ra}$ of Eq.~\eqref{eq:S-Qhaldane}, which connect a residual site $r$ to a parent site $a$, is replaced by a new site $s$. We write $\theta=\theta_\phi+\mathbf n\cdot\mathbf k$, where $\theta_\phi\in\{0,\pm\phi/2\}$ is the flux part and $\mathbf n\cdot\mathbf k=n_1k_1+n_2k_2$, with integers $n_{1,2}$, the momentum part. The new site couples to $a$ with $G_{sa}=m^{1/4}e^{i\theta_\phi/2}$ and to $r$ with $G_{sr}=m^{1/4}e^{-i\theta_\phi/2}e^{-i\mathbf n\cdot\mathbf k}$, so that $(G^\dagger G)_{ar}=\sqrt m\,e^{-i\theta}=(Q^\dagger)_{ar}$. This assigns each new site to the unit cell of its parent-site neighbor and keeps $G$ periodic in $\mathbf k$. Splitting the full phase symmetrically, $e^{\pm i\theta/2}$, would place the new sites at the bond centers, but $G$ would then be periodic only up to $\mathbf k$-dependent signs, which must be taken into account when the $k_y$ loops are closed. The parent sites then have the on-site term $c_2=3\sqrt t+6\sqrt\lambda$, whereas the residual sites of $H_1$ have only $2\sqrt t$ (nearest-neighbor-bond sites) or $2\sqrt\lambda$ (next-nearest-neighbor-bond sites). To make the diagonal of $G^\dagger G$ uniform, we attach to each residual site one dangling site, with coupling $(\sqrt t+6\sqrt\lambda)^{1/2}$ for the three nearest-neighbor-bond sites and $(3\sqrt t+4\sqrt\lambda)^{1/2}$ for the six next-nearest-neighbor-bond sites. The resulting $27\times11$ block $G$ (18 bond sites and 9 dangling sites) satisfies $G^\dagger G=c_2+H_1$.
 The full fourth-root Hamiltonian, $H_2=\left(\begin{smallmatrix}0&G^\dagger\\G&0\end{smallmatrix}\right)$, has $38$ bands.

\section{Dependence on the unit cell}
\label{sec:S-cell}

Assigning a site to a different unit cell, displaced by a lattice vector $\mathbf R$, multiplies the corresponding Bloch basis state by a phase $e^{\pm i\mathbf k\cdot\mathbf R}$. The Bloch Hamiltonian changes as $H(\mathbf k)\to V(\mathbf k)H(\mathbf k)V^\dagger(\mathbf k)$ with a diagonal unitary $V(\mathbf k)$, and every sector state changes in the same way. The spectra and Chern numbers are unchanged. The Uhlmann transport, however, is covariant only under $\mathbf k$-independent unitaries, so the Uhlmann phase of a loop changes, as does its Zak phase. If $\mathbf R=\mathbf a_1$, $V$ is constant along each $k_y$ loop and the amplitude $\mathcal A(k_x)$ is unchanged. A displacement with a component along $\mathbf a_2$ changes $\mathcal A(k_x)$ and, in general, the temperature at which it vanishes. Because $\rho_P$ and $\rho_R$ are diagonal blocks of the child state, $\rho_P$ depends only on the convention for the parent sites and $\rho_R$ only on that for the residual sites.
\begin{figure}[t]
	\centering
	\includegraphics[width=\textwidth]{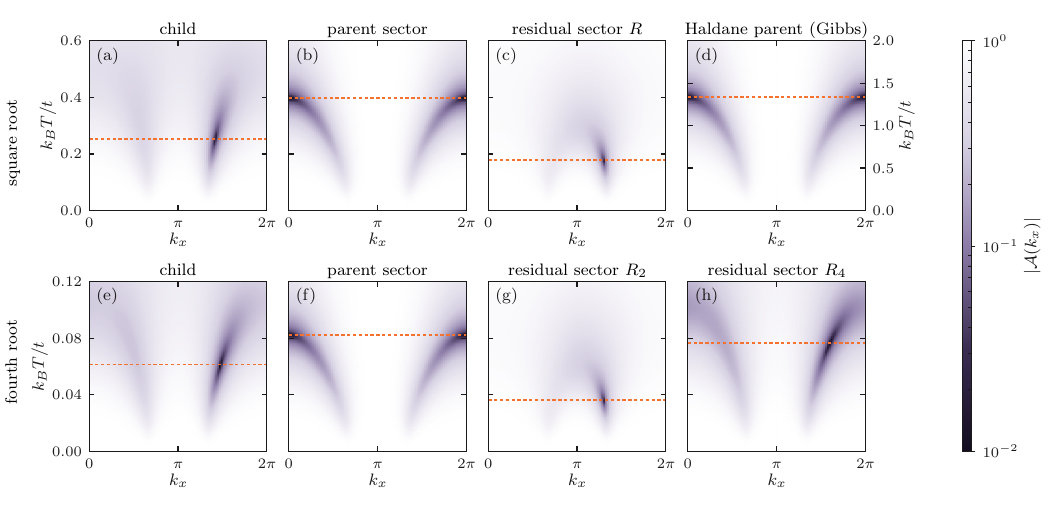}
	\caption{Modulus of the Uhlmann amplitude $\mathcal A(k_x)$ along the $k_y$ loops at $\phi=\pi/2$, on a logarithmic scale, for the states of Fig.~\Mref{fig:haldane} of the main text ($96\times36$ momenta). Dashed lines mark the temperatures at which $n_\U$ changes from $-1$ [$+1$ in (d)] to $0$. They pass through the zeros of $\mathcal A(k_x)$, which lie at $k_x=0$ for the parent-derived states in (b), (d), and (f).}
	\label{fig:S-amp2d}
\end{figure}

Table~\ref{tab:S-cell} lists the critical temperatures of the square-root Haldane model at $\phi=\pi/2$ for several conventions, specified by the change of the matrix $Q$ of Eq.~\eqref{eq:S-Qhaldane}. Multiplying a row of $Q$ by $e^{\pm ik_2}$ moves the corresponding residual site, and multiplying the column of sublattice B moves that sublattice. The parent-sector and Gibbs critical temperatures are the same for all conventions of the residual sites, whereas the child and residual-sector critical temperatures change by up to a factor of three. A displacement of sublattice B changes all critical temperatures except that of the residual sector. The ratio between the parent-sector and Gibbs critical temperatures stays between $0.28$ and $0.30$. In all cases, the Uhlmann numbers at low temperature are $-1$ for the child state and for the parent and residual sectors, and $+1$ for the parent Gibbs state.

\begin{table}[h]
\caption{Critical temperatures of the square-root Haldane model at $\phi=\pi/2$ for different unit-cell conventions: parent sector ($T_c^P$), Gibbs state of the Haldane parent ($T_c^G$), child Gibbs state ($T_c^{\mathrm{child}}$), and residual sector ($T_c^R$). Rows are numbered as in Eq.~\eqref{eq:S-Qhaldane}; rows 1, 4, and 9 are nearest-neighbor-bond sites. We use $24\times36$ momenta and temperature steps of $0.0025$ ($0.01$ for $T_c^G$).}
\label{tab:S-cell}
\begin{ruledtabular}
\begin{tabular}{lcccc}
Change of $Q$ & $T_c^P$ & $T_c^G$ & $T_c^{\mathrm{child}}$ & $T_c^R$\\
\hline
none [Eq.~\eqref{eq:S-Qhaldane}] & 0.396 & 1.335 & 0.251 & 0.176\\
row 1 $\times\,e^{-ik_2}$ & 0.396 & 1.335 & 0.149 & 0.101\\
row 4 $\times\,e^{-ik_2}$ & 0.396 & 1.335 & 0.524 & 0.554\\
row 9 $\times\,e^{ik_2}$ & 0.396 & 1.335 & 0.186 & 0.131\\
rows 2, 3, 5--8 $\times\,e^{ik_2}$ & 0.396 & 1.335 & 0.256 & 0.171\\
all rows $\times\,e^{ik_1}$ & 0.396 & 1.335 & 0.251 & 0.176\\
column B $\times\,e^{ik_2}$ & 0.214 & 0.755 & 0.216 & 0.176\\
column B $\times\,e^{-ik_2}$ & 0.736 & 2.515 & 0.239 & 0.176\\
\end{tabular}
\end{ruledtabular}
\end{table}

\section{Uhlmann amplitudes}
\label{sec:S-amp}

\begin{figure}[t]
	\centering
	\includegraphics[width=0.82\textwidth]{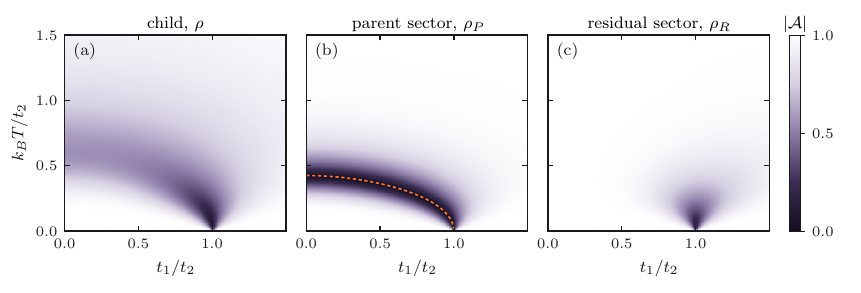}
	\caption{Modulus of the Uhlmann amplitude $\mathcal A=\Tr[\rho_{k_0}\Pop e^{\oint A_\U dk}]$ for the three states of the square-root SSH chain. The amplitude of the parent-sector state vanishes on the critical line $T_c^P$ (dashed). The amplitudes of the child and residual-sector states vanish only at the gap closing, $t_1=t_2$, $T\to0$.}
	\label{fig:S-amp}
\end{figure}

Figure~\ref{fig:S-amp} shows that the Uhlmann phases of the child and residual-sector states of the square-root SSH chain are well defined everywhere except at the gap closing. Their variation is therefore continuous, not the result of phase slips. The parent-sector amplitude, $\cos\alpha$, vanishes exactly at $T_c^P$, where the quantized phase jumps. Figure~\ref{fig:S-amp2d} shows the analogous information for the two-dimensional models at $\phi=\pi/2$. At the critical temperature, $\mathcal A(k_x)$ vanishes at a single momentum and $n_\U$ drops to zero. For the parent-sector states and for the Gibbs state of the Haldane parent, this zero lies at $k_x=0$, where the parent Bloch vector is planar (see Sec.~\Mref{sec:haldane} of the main text). For the child and residual-sector states, it lies at a generic momentum, $k_x\approx4.1$--$5.0$. 

\section{Fourth-root SSH chain and Creutz ladder}
\label{sec:S-fourth}

\begin{figure}[t]
\centering
\includegraphics[width=0.52\textwidth]{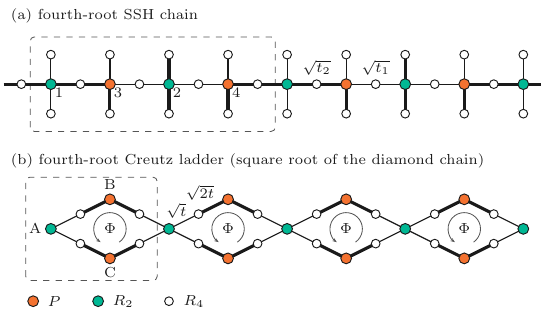}
\caption{Unit cells (dashed boxes) of (a) the fourth-root SSH chain and (b) the fourth-root Creutz ladder, i.e., the square root of the diamond chain. Orange and green circles are the sites of the square-root chains of Fig.~\Mref{fig:lattices} of the main text, which form the parent sector $P$ and the inner residual sector $R_2$. White circles are the added sites, which form the outer residual sector $R_4$. In (a), thick and thin lines are the couplings $\sqrt{t_2}$ and $\sqrt{t_1}$, and the sites of the square-root chain are numbered as in Fig.~\Mref{fig:lattices}(a). In (b), thin and thick lines are the couplings $\sqrt t$ and $\sqrt{2t}$, and each plaquette encloses the flux $\Phi$.}
\label{fig:S-lattices4}
\end{figure}

\subsection{Construction}

\textit{Fourth-root SSH chain.} The square-root SSH chain, $H_1=H(k)$ of Eq.~\Meqref{eq:Hssh}, acts on the sites $(1,2,3,4)$, with the parent sector $\{3,4\}$ and the residual sector $\{1,2\}$. Following Ref.~\cite{S-Marques2021b}, we place one site on each of its four bonds and attach two dangling sites to each of its four sites [Fig.~\ref{fig:S-lattices4}(a)]. The $12\times4$ block $G$ has the bond rows
\begin{equation}
G_b=\chg{-\begin{pmatrix}
\sqrt{t_2}&0&\sqrt{t_2}&0\\
0&\sqrt{t_1}&\sqrt{t_1}&0\\
0&\sqrt{t_1}&0&\sqrt{t_1}\\
\sqrt{t_2}\,e^{-ik}&0&0&\sqrt{t_2}
\end{pmatrix}}
\label{eq:S-Gssh}
\end{equation}
for the bonds 1--3, 2--3, 2--4, and 4--1, the last of which connects site 4 to site 1 of the next cell. They are followed by eight dangling rows with one nonzero entry each, which couple site 1 to two sites by $\sqrt{t_1}$, site 2 to two sites by $\sqrt{t_2}$, and each of the sites 3 and 4 to one site by $\sqrt{t_1}$ and to another by $\sqrt{t_2}$. Every site of $H_1$ then has two couplings $\sqrt{t_1}$ and two couplings $\sqrt{t_2}$, and \chg{$G^\dagger G=c_2-H_1$} with $c_2=2(t_1+t_2)$. The fourth-root Hamiltonian $H_2=\left(\begin{smallmatrix}0&G^\dagger\\G&0\end{smallmatrix}\right)$ has $16$ bands, eight of which are zero-energy flat bands in $R_4$.

\textit{Fourth-root Creutz ladder.} Here $H_1$ is the diamond chain of Eq.~\Meqref{eq:Hdiamond} with hopping $\sqrt2\,t$, with the parent sector $\{\mathrm B,\mathrm C\}$ and the residual sector $\{\mathrm A\}$. Its parent is a Creutz ladder (Sec.~\ref{sec:S-models}) with $c_1=4t^2$, and the eigenvalues of $c_1+H_P$ are $0$ and $2q_k^2$, with $q_k$ given below Eq.~\Meqref{eq:Hdiamond}. Following Ref.~\cite{S-Marques2023}, we place one site on each of the four bonds of a plaquette [Fig.~\ref{fig:S-lattices4}(b)]. With $\omega=e^{i\varphi/8}$, the $4\times3$ block in the basis $(\mathrm A,\mathrm B,\mathrm C)$ is
\begin{equation}
G=\chg{-\begin{pmatrix}
\sqrt t\,\omega^*&\sqrt{2t}\,\omega&0\\
\sqrt t\,\omega\,e^{ik}&\sqrt{2t}\,\omega^*&0\\
\sqrt t\,\omega&0&\sqrt{2t}\,\omega^*\\
\sqrt t\,\omega^*e^{ik}&0&\sqrt{2t}\,\omega
\end{pmatrix}},
\label{eq:S-Gcl}
\end{equation}
whose rows are the sites on the bonds $\mathrm A_n$--$\mathrm B_n$, $\mathrm B_n$--$\mathrm A_{n+1}$, $\mathrm A_n$--$\mathrm C_n$, and $\mathrm C_n$--$\mathrm A_{n+1}$. \chg{Going anticlockwise around a plaquette,} each of the eight couplings contributes the phase $\varphi/8$. Since A has four bonds and B and C have two, the diagonal of $G^\dagger G$ is uniform without dangling sites, and \chg{$G^\dagger G=4t-H_1$}. The seven bands of $H_2$ are $\pm(4t+\lambda)^{1/2}$, for the eigenvalues $\lambda\in\{0,\pm\sqrt2\,q_k\}$ of $H_1$, and a zero-energy flat band in $R_4$. At $\Phi=\Phi_0/2$, $q_k=2t$ and all bands are flat.

In both models, each added site belongs to the unit cell of its neighbor in the parent sector, and each dangling site to the cell of the site that carries it. 

\subsection{Parent sector}

By Eqs.~\Meqref{eq:rhoPn} and \Meqref{eq:W4}, $\rho_P$ has the eigenvectors of $H_P$ and the weights $W_\pm^{(2)}=W^{(2)}(s_\pm)$, with $W^{(2)}(s)=\frac12[\cosh(\beta\sqrt{c_2+s})+\cosh(\beta\sqrt{c_2-s})]$ and $s_\pm^2$ the eigenvalues of $c_1+H_P$: $s_\pm^2=c_1\pm E_k$ for the SSH chain, and $s_+^2=2q_k^2$ and $s_-=0$ for the Creutz ladder. Both parents have planar Bloch vectors, so Eqs.~\Meqref{eq:PhiU2} and \Meqref{eq:Tc} apply with $r=(W_+^{(2)}-W_-^{(2)})/(W_+^{(2)}+W_-^{(2)})$. We evaluate $\alpha$, defined below~\eqref{suppeq:s4}, with $4000$ momenta. Table~\ref{tab:S-Tc4} lists critical temperatures at representative parameters. The ratio between the critical temperatures of the square-root and fourth-root chains ranges from $3.26$ at $t_1=0$ to $4.65$ as $t_1\to t_2$ for the SSH chains, and from $2.83$ as $\Phi\to0$ to $3.26$ at $\Phi=\Phi_0/2$ for the diamond chain and the fourth-root Creutz ladder.

\begin{table}[h]
\caption{Parent-sector critical temperatures $T_c^P$ of the fourth-root chains and of the square-root chains from which they are built [Figs.~\Mref{fig:ssh}(b) and \Mref{fig:diamond}(b) of the main text], their ratio, and the temperature $T_c^{R_4}$ at which the Uhlmann amplitude of the sector $R_4$ of the fourth-root Creutz ladder changes sign\chg{, from the discrete transport with $N_k=400$ and $k_0=0$. The values of $T_c^P$ follow from $\alpha$ with $4000$ momenta}. We use $t_2=1$ and $t=1$.}
\label{tab:S-Tc4}
\begin{ruledtabular}
\begin{tabular}{lcccc}
Model & $T_c^P$ & $T_c^P$ (square root) & Ratio & $T_c^{R_4}$\\
\hline
fourth-root SSH chain, $t_1/t_2=0$ & 0.1303 & 0.4252 & 3.26 & --\\
fourth-root SSH chain, $t_1/t_2=0.3$ & 0.1099 & 0.4031 & 3.67 & --\\
fourth-root SSH chain, $t_1/t_2=0.6$ & 0.0818 & 0.3348 & 4.09 & --\\
fourth-root SSH chain, $t_1/t_2=0.9$ & 0.0409 & 0.1843 & 4.51 & --\\
fourth-root Creutz ladder, $\Phi/\Phi_0=0.1$ & 0.0721 & 0.2161 & 3.00 & 0.1455\\
fourth-root Creutz ladder, $\Phi/\Phi_0=0.25$ & 0.1443 & 0.4584 & 3.18 & 0.2164\\
fourth-root Creutz ladder, $\Phi/\Phi_0=0.5$ & 0.1843 & 0.6014 & 3.26 & 0.2517\\
\end{tabular}
\end{ruledtabular}
\end{table}

\textit{Flat-band limits.} At $t_1=0$ for the SSH chain and at $\Phi=\Phi_0/2$ for the Creutz ladder, $s_+=\Omega$ and $s_-=0$ at all $k$, with $\Omega=\sqrt2$ and $2\sqrt2$, respectively. Then $r$ does not depend on $k$, and, as in Sec.~\ref{sec:S-uhlmann}, $T_c^P$ follows from $r=\sqrt3/2$, i.e., $W_+^{(2)}/W_-^{(2)}=(2+\sqrt3)^2$, with $W_-^{(2)}=\cosh(\beta\sqrt{c_2})$ and $W_+^{(2)}=W^{(2)}(\Omega)$. The roots are $T_c^P=0.13032$ ($c_2=2$, $\Omega=\sqrt2$) and $0.18430$ ($c_2=4$, $\Omega=2\sqrt2$), the maxima of the lines in Figs.~\Mref{fig:fourth}(b) and \Mref{fig:fourth}(g). Neglecting $\cosh(\beta\sqrt{c_2-\Omega})$ compared with $\cosh(\beta\sqrt{c_2+\Omega})$ and replacing each hyperbolic cosine by half an exponential gives $W_+^{(2)}/W_-^{(2)}\simeq\frac12e^{\beta(\sqrt{c_2+\Omega}-\sqrt{c_2})}$ and hence Eq.~\Meqref{eq:TcFlat4}, which yields $0.13031$ and $0.18428$.

\subsection{Zero-temperature limits}

Table~\ref{tab:S-T04} lists the low-temperature phases of the fourth-root SSH chain, which satisfy Eq.~\Meqref{eq:T04}. 
For the fourth-root Creutz ladder at $T=0.01$ and $\Phi/\Phi_0=0.1$, $0.25$, $0.5$, $0.75$, and $0.9$, the child phase equals $-3\pi/4$ and $\Phi_\U^{R_4}=\pi$, whereas the child phase of the diamond chain is $-\pi/2$, in agreement with Eq.~\Meqref{eq:T04} modulo $\pi$.

\begin{table}[h]
\caption{Uhlmann phases of the fourth-root SSH chain at $T=0.01\,t_2$ ($N_k=600$, $k_0=0$) for the child state ($\Phi_\U$) and the sectors $R_2$ and $R_4$, together with the child phase of the square-root SSH chain ($\Phi_\U^{(2)}$). The last column is the right-hand side of Eq.~\Meqref{eq:T04}.}
\label{tab:S-T04}
\begin{ruledtabular}
\begin{tabular}{cccccc}
$t_1/t_2$ & $\Phi_\U$ & $\Phi_\U^{R_2}$ & $\Phi_\U^{R_4}$ & $\Phi_\U^{(2)}$ & $\frac12\big(\Phi_\U^{(2)}+\Phi_\U^{R_4}\big)$\\
\hline
0.3 & $2.2795$ & $0.1385$ & $2.9189$ & $1.6400$ & $2.2795$\\
0.6 & $2.3233$ & $0.5303$ & $2.8107$ & $1.8359$ & $2.3233$\\
1.4 & $-0.2587$ & $-0.7424$ & $-0.1462$ & $-0.3712$ & $-0.2587$\\
\end{tabular}
\end{ruledtabular}
\end{table}

\subsection{Outer residual sector of the fourth-root Creutz ladder}

\textit{Symmetry.} Let $X$ be the permutation matrix that exchanges the first two and the last two rows of $G$, i.e., the two bond sites next to $\mathrm B_n$ and the two next to $\mathrm C_n$ [see Fig.~\ref{fig:S-lattices4}(b)], and let $D_k=\mathrm{diag}(e^{ik},1,1)$. Equation~\eqref{eq:S-Gcl} satisfies
\begin{equation}
G(k)=X\,G^*(k)\,D_k,\qquad\text{hence}\qquad GG^\dagger(k)=X\big[GG^\dagger(k)\big]^*X^T.
\label{eq:S-mirror}
\end{equation}
This is the mirror reflection through the B and C sites of a plaquette, which exchanges $\mathrm A_n$ and $\mathrm A_{n+1}$ (the factor $D_k$) and reverses the flux, combined with complex conjugation, which restores the flux. Since $\rho_{R_4}$ is a function of $GG^\dagger$, $\rho_{R_4}(k)=X\rho_{R_4}^*(k)X^T$ at every $k$, with the same real orthogonal matrix $X$. In Eq.~\eqref{eq:S-discrete}, the polar factors then satisfy $U_j=XU_j^*X^T$, and
\begin{equation}
\mathcal A=\Tr\big[\rho_0U_{N-1}^\dagger\cdots U_0^\dagger\big]=\Tr\big[X\rho_0^*U_{N-1}^T\cdots U_0^TX^T\big]=\mathcal A^*.
\end{equation}
The Uhlmann amplitude is therefore real, $\Phi_\U^{R_4}\in\{0,\pi\}$, and the phase can change only where $\mathcal A$ vanishes, at $T_c^{R_4}$. For the child state, the same operation acts on the site A through the $k$-dependent matrix $D_k$, and the argument does not apply. With the unit cell of Fig.~\ref{fig:S-lattices4}(b), $T_c^{R_4}$ exceeds $T_c^P$ at all fluxes, by at least a factor of $1.37$, which is reached at $\Phi=\Phi_0/2$.

\textit{Unit cell.} Assigning the bond sites to other unit cells multiplies the rows of $G$ by phases $e^{-in_jk}$, $j=1,\dots,4$ (Sec.~\ref{sec:S-cell}). If $n_1+n_2=n_3+n_4$, Eq.~\eqref{eq:S-mirror} still holds up to a phase that cancels in $GG^\dagger$, and the amplitude remains real. By the symmetry, the highest band of $GG^\dagger$ has equal weights on the two sites of each pair, so moving one site of each pair to the neighboring cell changes its Zak phase by $2\pi\times\frac12=\pi$. This is the case if each bond site is assigned to the cell of its A neighbor ($n_2=n_4=1$, $n_1=n_3=0$). In this convention, $\Phi_\U^{R_4}$ tends to $0$ instead of $\pi$ at low temperature, and the child phase tends to $-\pi/4$, in agreement with Eq.~\Meqref{eq:T04}.
$\Phi_\U^{R_4}=0$ at all temperatures for $\Phi/\Phi_0<0.92$, whereas for $\Phi/\Phi_0>0.92$ it equals $\pi$ in a window of intermediate temperatures that widens as $\Phi\to\Phi_0$, e.g., $0.11<T<0.29$ at $\Phi/\Phi_0=0.95$. The parent-sector phase does not depend on this choice.

\textit{Base point.} Under $\varphi\to2\pi-\varphi$, $\omega\to e^{i\pi/4}\omega^*$, and one finds $G(k;\Phi_0-\Phi)=R\,G^*(\pi-k;\Phi)\,C$, with the constant diagonal unitaries $R=\chg{\mathrm{diag}(e^{-i\pi/4},e^{-3i\pi/4},e^{i\pi/4},e^{3i\pi/4})}$ and $C=\chg{\mathrm{diag}(1,i,-i)}$. The model at $\Phi_0-\Phi$ is thus, up to a $k$-independent unitary, the complex conjugate of the model at $\Phi$ with $k\to\pi-k$. Since complex conjugation and the reversal of the loop each conjugate the amplitude, the Uhlmann amplitudes at $\Phi_0-\Phi$ with base point $k_0$ equal those at $\Phi$ with base point $\pi-k_0$. The spectra and the parent-sector phase, which does not depend on $k_0$, are symmetric about $\Phi_0/2$, whereas the child and $R_4$ phases in Fig.~\Mref{fig:fourth} are not. For example, with $k_0=0$, $T_c^{R_4}=0.1455$ at $\Phi=\Phi_0/10$ and $0.1296$ at $\Phi=9\Phi_0/10$, whereas at $\Phi=9\Phi_0/10$ with $k_0=\pi$, $T_c^{R_4}=0.1455$.

\subsection{Amplitudes and convergence}

\begin{figure}[t]
\centering
\includegraphics[width=0.82\textwidth]{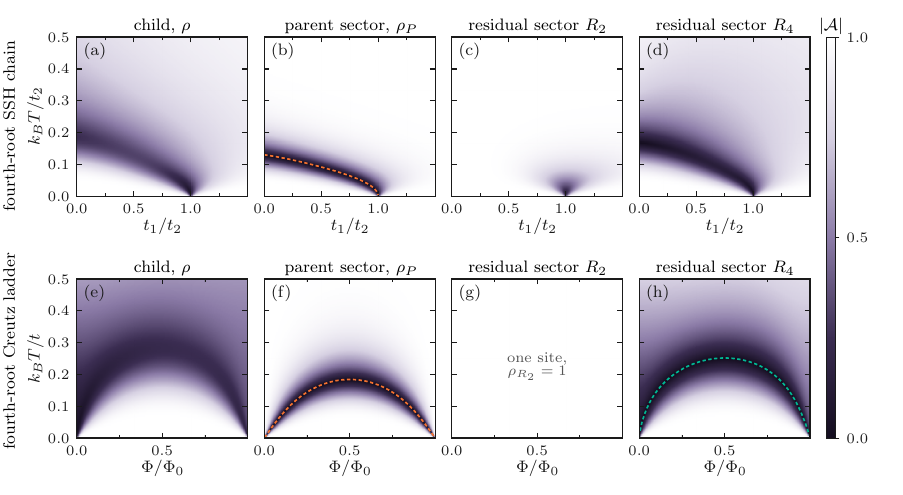}
\caption{Modulus of the Uhlmann amplitude for the states of Fig.~\Mref{fig:fourth} of the main text, all from the numerical transport ($N_k=400$, $k_0=0$). Dashed lines: $T_c^P$ in (b) and (f), and $T_c^{R_4}$ in (h).}
\label{fig:S-amp4}
\end{figure}

The maps of Figs.~\Mref{fig:fourth} and \ref{fig:S-amp4} use $t_1/t_2=0.01,0.02,\dots,1.5$ without $t_1=t_2$, $150$ equally spaced fluxes from $0.005\,\Phi_0$ to $0.995\,\Phi_0$, and $125$ equally spaced temperatures from $0.004$ to $0.5$. For the fourth-root SSH chain with $|t_1/t_2-1|>0.05$, the moduli of the amplitudes of the child state and of the sectors $R_2$ and $R_4$ exceed $0.146$, $0.41$, and $0.013$, respectively, so their phases vary continuously. The smallest values of $|\mathcal A|$ in the sector $R_4$ occur for $t_1\to0$ at $T\approx0.17$: at $t_1=0$, this amplitude is real and changes sign at $T=0.170$, and for small $t_1$ its minimum modulus grows as $0.42\,t_1$. The rapid drop of $\Phi_\U^{R_4}$ in Fig.~\Mref{fig:fourth}(d) is a remnant of this jump. For the fourth-root Creutz ladder, the modulus of the child amplitude exceeds $0.085$ for $0.05<\Phi/\Phi_0<0.95$, and the amplitudes of the sectors $P$ and $R_4$ vanish only on the lines $T_c^P$ and $T_c^{R_4}$. Increasing $N_k$ from $400$ to $1600$ changes the phases of the child state and of the sectors $R_2$ and $R_4$ of the fourth-root SSH chain ($t_1/t_2=0.3$, $0.6$, and $1.2$) by at most $2.5\times10^{-4}$, and the child phase of the fourth-root Creutz ladder ($\Phi/\Phi_0=0.1$, $0.25$, and $0.5$) by at most $3.5\times10^{-4}$, for $0.05\leq T\leq0.3$, and $T_c^{R_4}$ by at most $10^{-5}$.

\section{Noninteracting fermions: numerical methods}
\label{sec:S-fermions}

This section gives the numerical details behind Sec.~\Mref{sec:fermions} and Figs.~\Mref{fig:fddomes} and \Mref{fig:fdmaps} of the main text.

\textit{Critical temperatures.} The critical temperatures of Fig.~\Mref{fig:fddomes} solve Eq.~\Meqref{eq:Tcavg}, with $\langle s\rangle_\theta$ evaluated by the midpoint rule on $2048$ angles ($1024$ in $[0,\pi]$, by symmetry) and $\ln\zeta$ evaluated in a form that is stable at low temperature. We use $E(\theta)$ of Sec.~\Mref{sec:fdssh} for the square-root SSH chain and $q^2(\theta)$ of Eq.~\Meqref{eq:qtheta} for the diamond chain. For each point $(t_1/t_2,\mu)$ or $(\Phi,\mu)$, a scan of $64$ logarithmically spaced temperatures in $[10^{-5},3]$ (in units of $t_2$ or $t$) locates the sign changes of $\langle s\rangle_\theta-\frac12$, and bisection in $\ln T$ refines them. The grids are $90$ values of $t_1/t_2\in[0,0.999]$ and $90$ values of $\mu$ from $\mu^*$ to $-3\,t_2$ for the square-root SSH chain, and $90$ fluxes in $(0,\Phi_0/2]$, mirrored to $\Phi_0-\Phi$, and $90$ values of $\mu\in[-5t,0)$ for the diamond chain, shown up to $|\mu|=4t$. At all $8100$ points of each grid, the scan finds exactly one sign change, so the $\pi$ region is bounded by a single critical temperature, and $T_c^{\mathrm{FD}}<T_c^P$, as required by Eq.~\Meqref{eq:bound}, except at $37$ and $180$ points, respectively, where the two agree to double precision because $|\mu|-\varepsilon_\pm\gg T_c$ at the momenta that dominate $\langle s\rangle_\theta$, so that Pauli blocking is exponentially small. The closed form~\Meqref{eq:Tccaging} agrees with the numerical solution, and so does the slope~\Meqref{eq:Tcsmall}, which we checked at $\Phi/\Phi_0=0.1$, $0.25$, and $0.5$.

\textit{Trivial window.} For the square-root SSH chain, the phase vanishes at all temperatures in the window $\mu^*<\mu\leq0$ of Sec.~\Mref{sec:fdssh}. On a grid of $49$ values of $t_1/t_2\in[0.02,0.98]$, $40$ values of $\mu$ from $0$ to $0.995\,\mu^*$, and $400$ temperatures in $[10^{-4},3]\,t_2$, we find $\langle s\rangle_\theta-\frac12\geq0.0039$, with the minimum next to $\mu^*$.

\textit{Child and residual sectors.} The maps of Fig.~\Mref{fig:fdmaps} use the discrete transport of Sec.~\ref{sec:S-uhlmann} with $N_k=400$ and $k_0=0$, $121$ values of $\mu\in[-3\,t_2,0]$ and $150$ temperatures in $[0.01,1.5]\,t_2$ for the square-root SSH chain, and $151$ values of $\mu\in[-5t,0]$ and $150$ temperatures in $[0.01,2]\,t$ for the diamond chain. The moduli of the Uhlmann amplitudes on these grids are at least $0.385$ and $0.801$ for the child and residual states of the square-root SSH chain and $0.261$ for the child state of the diamond chain, so these phases are well defined everywhere. The halves with $\mu>0$ follow from Eq.~\Meqref{eq:holes}, which we verified at sample points 
of the child and residual states. On the same grids, the discrete transport of $\rho_P^{\mathrm{FD}}$ reproduces the analytical amplitude $-\cos(\pi\langle s\rangle_\theta)$ 
for the square-root SSH and diamond chains at $t_1/t_2=0.6$ and 
at $\Phi=\Phi_0/4$, respectively, 
and it gives the same quantized phase at all grid points.

\end{document}